\documentclass[twocolumn,showkeys]{openjournal}
\usepackage{float}
\usepackage{amsmath}

\usepackage{hyperref}
\hypersetup{
    unicode, 
    colorlinks=true,
    linkcolor=linkcolor,
    citecolor=linkcolor,
    filecolor=linkcolor,
    urlcolor=linkcolor,
}
\usepackage{color,colortbl}
\definecolor{linkcolor}{rgb}{0.0,0.3,0.5}
\usepackage{tensind}
\tensordelimiter{?}
\DeclareGraphicsExtensions{.bmp,.png,.jpg,.pdf}
\usepackage{verbatim}
\usepackage[normalem]{ulem}
\usepackage{soul}
\begin{document}

\title{Fast, accurate integration of coupled radiative transfer and chemistry}

%\author[orcid=0000-0000-0000-0001,sname='Odesse']{Padraic Odesse}
% AAS only
%\author[sname='Odesse']{Padraic Odesse}
%\affiliation{McMaster University}
%\email[show]{odessep@mcmaster.ca}  
%
%\author[sname='Wadsley']{James Wadsley}
%\affiliation{McMaster University}
%\email{wadsley@mcmaster.ca}  

%\author{Author 1\orcidlink{0000-0000-0000-0000}}
\author{Padraic Odesse$^1$}
\author{James Wadsley$^1$}% \orcidlink{0000-0001-8745-0263}}
\email{odessep@mcmaster.ca}
\email{wadsley@mcmaster.ca}
\affiliation{$^1$Department of Physics \& Astronomy, McMaster University, 280 Main St W, Hamilton, ON L8S 4L8, Canada}

\begin{abstract}

% You could start with "We present..." if that helps.

%All astrophysical radiative transfer codes must contend with limited spatial and temporal resolutions. Correctly modelling the non-equilibrium evolution of radiation fronts is critical to obtaining accurate estimates of energy from radiative feedback, and for establishing the ionization states of the interstellar medium. 
We present an adaptive timestep radiative transfer scheme to capture evolving ionization fronts, with a second-order predictor-corrector integrator for coupled evolution of radiation and chemistry. 
This scheme, coupled with reverse ray-tracing, allows us to accurately model radiation-driven, non-equilibrium evolution with minimal computational cost, scaling with the small number of rapidly ionizing elements.
%Using adaptive timesteps that are only short near the ionization front, with longer timesteps elsewhere, we can accurately model the non-equilibrium evolution of ionization fronts without incurring significant computational expense for the rest of the simulation. % Note: reverse ray-tracing makes this possible.
Unlike iterative approaches, this scheme enables fully consistent integration of hydrodynamics, radiation, and chemistry on the shortest relevant timescale. 
The method employs a novel, local timestep criterion plus 
a non-local limiter for neighbouring fluid elements to ensure that they adapt their timestep before the radiation front arrives.
We demonstrate the method's performance using the ionization of a one-dimensional, pure hydrogen slab. %The adaptive timestep method enables a speedup that is roughly inversely proportional to the fraction of the volume which is currently photo-ionizing. 
The integration method applies to 3D radiative and hydrodynamic simulations whether particle or grid-based.  However, it requires a locally-updateable radiative transfer scheme (such as reverse ray tracing) to take full advantage of the adaptive timestep.
%Our method achieves the same [{goal/effect/outcome}] as iterative solvers for radiation: carefully evolving the opacity of gas together with the flux it experiences. It has [{competitive/cheaper}] cost to the iterative approach, with the added benefit of [{improving other related physics --- XPBD idea...}]. 

\end{abstract}


\section{Introduction} \label{sec:introduction}

%% How is radiative transfer generally solved? %%
%% Need to give context to iterative method, etc. %%
There are two main categories of methods to solve radiative transfer (RT) in astrophysical simulations.
The first are moment methods, which treat radiation like a fluid and employ a reduced speed of light for radiation flowing through the medium \citep{rosdahl_ramses-rt_2013, kannan_arepo-rt_2019}. These methods scale independently of the number of sources and are comparably expensive to hydrodynamics per step, but require more steps and are diffusive in direction (i.e. light does not travel in straight lines and rays will not cross correctly for popular lower-order schemes).  For physical realism, the reduced speed of light still needs to be much faster than the sound speed, forcing a small timestep and frequent RT calculations.
The second are ray-tracing schemes, which solve the radiative transfer equation directly, and typically transfer radiation instantaneously ($c\rightarrow\infty$) and thereby avoid prohibitively small timesteps \citep{mellema_c2-ray_2006, pawlik_traphic_2008, wunsch_tree-based_2021}. These methods are more expensive than moment methods per step, but not necessarily over a fixed time interval.  
They are more accurate, depending on the chosen directional resolution, and not intrinsically diffusive.  
Modern \textit{reverse} ray tracing methods 
(e.g. \textsc{trevr2}, \textsc{TreeRay}) are able to reduce the scaling with number of elements ($N$, sources and absorbers) to a lower order $\sim N\log_2N$ \citep{grond_trevr_2019, wunsch_tree-based_2021, wadsley_trevr2_2024}. 

%% Why is an iterative scheme used? %%
All methods that attempt to solve radiative transfer in astrophysics must contend with the high optical depths of individual fluid elements and the short timescales for evolving ionization fronts. These are particular challenges for galactic scale simulations. 

% over one cell or particle. 
Corrections for high local optical depths are uncommon in the literature. \citet{abel_photon-conserving_1999} proposed a general correction over the finite volume of a fluid element:
\begin{equation}
    \label{eqn:abel_correction}
    \frac{dn_\text{HI}}{dt}=\frac{\zeta (1-e^{-\Delta\tau_\nu})}{V_\text{cell}}
\end{equation}
where $\zeta$ is the photoionization rate in units of photons absorbed per second. This lets ionization fronts evolve at the correct speed, even through fluid elements with high optical depths, because it 
matches the number of photons removed from the beam with the number of ionizations.  For comparison, in the \textsc{traphic} code \citep{pawlik_traphic_2008}, the number of photons absorbed by a fluid element is compared against the number of ionizations that took place, and any excess photons are returned to the beam. Radiative transfer codes should have equivalent corrections in place to handle fluid elements with large optical depths.

The second key challenge, and the target of this work, is rapidly evolving ionization fronts, where opacities may evolve quickly compared to hydrodynamical timescales (a common target for the default radiation step).  The \citet{abel_photon-conserving_1999} approach required a prohibitively short global timestep, linked to the minimum ionization % light?
crossing time per-cell. 
\citet{mellema_c2-ray_2006} proposed iterating the radiative transfer solve to build a self-consistent, time-averaged optical depth for each fluid element, 
\begin{equation}
    \langle\Delta\tau_\nu\rangle=(1-\langle x_\text{ion}\rangle)n_\text{HI}\sigma_\nu\Delta r,
\end{equation}
where $\langle x_\text{ion}\rangle$ is the time-averaged ionization fraction, $\sigma_\nu$ the ionization cross-section, and $\Delta r$ is the thickness of the element itself. 
The photoionization rate over one fluid element is then computed using this time-averaged optical depth and includes the optically thick correction,% is averaged over the fluid element, %which accounts for variation across the fluid element, 
\begin{equation}
\zeta=\frac{1}{4\pi r^2}\int_{\nu_\text{th}}^\infty\frac{L_\nu\sigma_\nu e^{-\langle\tau_\nu\rangle}}{h\nu}\frac{1-e^{-\langle\Delta\tau_\nu\rangle}}{\langle n_\text{HI}\rangle  V_\text{shell}} d\nu, 
%\zeta=\frac{1}{4\pi r^2}\int_{\nu_\text{th}}^\infty\frac{L_\nu\sigma_\nu e^{-\tau_\nu}}{h\nu}\frac{1-e^{-\Delta\tau_\nu}}{\Delta\tau_\nu} d\nu, 
\label{eqn:mellema_correction}
\end{equation} % Note: added $1/r^2$, added implicit $\sigma_\nu/sigma_nu$ back in, converting denominator to tau
where %$\zeta$ is the photoionization rate, 
$L_\nu$ is the spectral energy distribution of an ionizing source at distance $r$, $\tau_\nu$ is the optical depth between the source and the start of the element ($r-\Delta r/2$), and $\Delta\tau_\nu$ is the optical depth across the element itself. %and $n_\text{HI}V_\text{shell}$ is the fraction of hydrogen atoms in the fluid element that are ionized. 
%This correction is also used in our {\textsc{trevr2}} code \citep{wadsley_trevr2_2024}. % Not exactly, because their correction includes the iterative part to find time averaged optical depth. Ours is similar to Abel, and we have a different solution for the time part from Mellema
By using the time-averaged optical depth, \citet{mellema_c2-ray_2006} are no longer constrained to use a timestep set by the ionization crossing time per cell. 
This process of iterating both radiation and chemistry each step until the opacity converges was first proposed by \citet{schmidt-voigt_influence_1987}, and has become a common approach in a number of codes (e.g. \textsc{TreeRay}, \citealt{wunsch_tree-based_2021}). 

We note in passing that all astrophysical codes with chemistry that we are aware of sub-step the chemistry solver (i.e. evolve the ionization state using multiple steps for each individual fluid element to ensure chemistry is evolved accurately).  This includes RT codes (e.g. \citealt{rosdahl_ramses-rt_2013, smith_grackle_2017, grond_trevr_2019}).  However, this does not ensure that the radiation field is evolved self-consistently.

The opacity to photoionize hydrogen, for example, is proportional to the neutral hydrogen fraction of a fluid element, which in turn depends on the photoionization rate, which is proportional to the flux of radiation received by the element. If the neutral fraction of an element, or nearby elements between it and a source (see Equation~\ref{eqn:mellema_correction}), change by a large amount over a timestep, the opacities will be out-of-date and lead to incorrect ionization rates. The necessary timescale to follow these opacity changes is on the order of the ionization or recombination time, whichever is shorter (e.g. \citealt{pawlik_traphic_2008}). 
However, re-computing radiation on such a short timescale can be prohibitively expensive, so the goal is to correct for this behaviour affordably. Many groups focus on achieving the correct equilibrium state. 
For example, \textsc{traphic}'s approach of detailed photon accounting across steps should approach the correct final size for static ionized regions when the opacities reach their equilibrium values.  In this case,
small timesteps are still required to control noise in the solution  \citep{pawlik_traphic_2008}.

% Pawlik \& Schaye 2008 -- 12200 steps per t_recomb!

As a forward ray-tracing method, \textsc{C2-Ray} \citep{mellema_c2-ray_2006} is forced to recompute radiative transfer over the entire simulation domain each iteration. This ultimately limits the feasibility of %using the time-averaged optical depth to correct the photoionization of optically thick elements as per 
their correction from Equation \ref{eqn:mellema_correction}. 
A reverse ray-tracing code (i.e. \textsc{trevr2}, \citealt{wadsley_trevr2_2024}) can recompute the radiation field locally, and thereby address both %provide a unified solution to 
the problems of spatial and temporal resolution by providing efficient flux updates on a small timestep cadence exactly where they are needed. 
%With \textsc{trevr2}, we have the advantage of being able to compute the radiation field of each fluid element independently.  
Therefore, we propose using locally adaptive timesteps to solve all the physics (RT, chemistry, and hydrodynamics) on appropriately short time scales in the small fraction of the volume where opacity is changing quickly, rather than an iterative approach. The remainder of the volume is free to evolve on longer timesteps. 
We build this adaptive timestep method on top of a second-order predictor-corrector RT integrator. As we show below, this method reliably tracks the non-equilibrium evolution of the radiation and chemistry states.

%% Outline of the paper
The outline of this paper is as follows. In Section~\ref{sec:methods}, we describe the 1D code, \textsc{RadT1d}, which we developed to test the integration, mimicking the RT set-up of \textsc{trevr2} in \textsc{Gasoline2} \citep{wadsley_trevr2_2024}. We then present the predictor-corrector integrator for chemistry and radiative transfer.  We then discuss global timestep constraints and propose a radiation timestep criterion for adaptively maintaining a given accuracy.  Timesteps in nearby gas must also be limited to be able to respond to rapid state changes during future steps.  We outline a strategy to ensure this for a hierarchical timestep scheme.
In Section~\ref{sec:results}, we present results showing the scaling of our integration method, the speedup achieved by the adaptive timestep criterion, and the necessity of the timestep limiter for neighbouring fluid elements. In Section~\ref{sec:discussion} we discuss the limitations of the method, contrast it with other methods, and consider potential applications. Finally, in Section~\ref{sec:conclusions}, we summarize our findings.

%\section{Motivation} \label{sec:motivation}

\section{Methods} \label{sec:methods}

\subsection{Radiation Solver}

%{RadT1d and basic methods here -- as proxy for general ray trace codes.  Also remark on the optically thick correction being used.  Note that equation 1 lays it out already, we can just say that since we have narrow bands, we can use a simple form like eqn. \ref{eqn:otcorrection}.}

%\subsection{One-dimensional slab test}

\textsc{RadT1d} is our one-dimensional ray-tracing code.  It has a fixed spatial resolution per gas element and employs the same power-of-two hierarchical time-stepping scheme as \textsc{Gasoline2}, described in Section~\ref{sec:integrator}.   It also uses the same semi-implicit, sub-stepped chemistry solver as the \textsc{Gasoline2} code.  
It has been used as a testbed for RT development and accurately reproduces the behaviour of \textsc{trevr} and \textsc{trevr2} along a single direction.  It does not currently solve hydrodynamics or any physics other than radiative transfer and chemistry.  It is well-suited to simulating spherical and one or two-sided slab geometries for HII regions and photodissociation regions, similar to the \textsc{Cloudy} code \citep{ferland_cloudy_2013}, but with simplified, non-equilibrium chemistry. 

\textsc{RadT1d} supports multi-band radiative transfer using the approach of \citet{baumschlager_spectral_2024}.   In the tests below, we focus on the ionization of HI by a monochromatic source.
%and assume that the state of the gas (temperature) remains constant over one fluid element.  
As in \textsc{trevr2}, we correct the flux $F_i$ experienced within a fluid element using
\begin{equation}
    F_i=F_\text{S}\,\bigg(\frac{1-e^{-\Delta\tau_i}}{\Delta\tau_i}\bigg),\label{eqn:otcorrection}
\end{equation}
where $F_\text{S}\,$ is the flux incident upon on the surface of the fluid element and $\Delta\tau_i$ the optical depth across the element itself.  This is the limit of \citet{mellema_c2-ray_2006}'s approach (Equation \ref{eqn:mellema_correction}) for a narrow band in frequency. 
%It gives exact ionization rates independent of any sub-grid chemistry variations with a cell.
%We use this correction in our tests, and find that low resolution solutions agree with high resolution solutions. 
%In particular, 
%To break these assumptions would require a full treatment of the sub-grid phases within a fluid element, necessitating a more complicated model which we will develop in a future paper.
We use \textsc{RadT1d} to test the performance of the predictor-corrector integrator, the adaptive timestep, and the timestep limiter.  

\subsection{Integrator}
\label{sec:integrator}

We begin by describing our second-order predictor-corrector solver incorporating radiation and chemistry.  
Our approach is general and we present it in 
the context of factor of two, hierarchical timestep schemes,
such as those used by several commonly used hydro codes, e.g. \textsc{Gasoline2} \citep{wadsley_gasoline_2004, wadsley_gasoline2_2017}, \textsc{arepo} \citep{springel_arepo_2010} and \textsc{gizmo} \citep{hopkins_gizmo_2015}.  
This represents an improvement over the first-order scheme originally used for radiation in \textsc{trevr2}.

The underlying scheme is a Kick-Drift-Kick (KDK) scheme.  We include the accompanying updates to position, $x$, and velocity, $v$ (and acceleration $a$) to make the synchronization with the standard dynamical KDK scheme clear.
We first illustrate it for one step, $n$ to $n+1$.

At the start of a step $n$ (time $t$ and timestep $\Delta t$), we have current values for $x^n$, $v^n$, $a^n$, radiative fluxes $F^n$, and the thermodynamic state $Y^n$ and relevant hydrodynamics inputs that affect them, $\text{Hydro}^n$.  For simplicity, we include the temperature information in $Y^n$.  All quantities related to hydrodynamics inputs such as the density and $PdV$ heating rates are collectively labelled as ${\text{Hydro}^n}$.  They are a product of the gravity and hydro calculation steps (SPH in the case of \textsc{Gasoline2}).  

We first update values, including the thermodynamic state, $Y^n$, to the middle of the step, $n+1/2$, using the radiation and hydrodynamics values from the start point of the step ($F^n$, $\text{Hydro}^n$). This is effectively a half-kick,  
\begin{eqnarray}
    v^{n+1/2} &=& v^{n} + \frac{\Delta t}{2} a^n\\
    Y^{n+1/2} &=& Y^n + \frac{\Delta t}{2}\frac{dY}{dt}(F^n,  \text{Hydro}^n).\label{eqn:Ykickopen}
\end{eqnarray}
For a simple case (e.g. adiabatic gas), we could integrate using a simple update of the form of Equation~\ref{eqn:Ykickopen} above.
In practice, the chemistry is sub-stepped with a semi-implicit integration scheme using smaller timesteps as necessary \citep{wadsley_gasoline2_2017}.  The outcome remains first-order with respect to the radiative fluxes and hydro quantities.  Semi-implicit sub-steps avoid any extrapolation for rapidly changing quantities such as species abundances that are constrained to be non-negative and obey physical constraints (e.g. for the 3 Helium species, where $\sum_{i=0}^2 Y_{\text{He},i} = Y_\text{He}$).

We then perform a drift,
\begin{eqnarray}
    x^{n+1} &=& x^{n} + {\Delta t}\ v^{n+1/2}.
\end{eqnarray}
Given that our equations are not separable,
we must predict the state at the end of the step ($Y_\text{pred}^{n+1}$),
\begin{eqnarray}
    v^{n+1}_\text{pred} &=& v^{n+1/2} + \frac{\Delta t}{2}\ a^{n} \\
    Y^{n+1}_\text{pred}&=&Y^{n+1/2} + \frac{\Delta t}{2}\frac{dY}{dt}(F^n, \text{Hydro}^n).\label{eqn:Ypred}
\end{eqnarray}
This occurs as part of the drift.  Again, we allow chemistry sub-steps when solving Equation~\ref{eqn:Ypred}.

With these updates we can compute gravity and hydrodynamics at the end of the step, $a^{n+1}$ and $\text{Hydro}^{n+1}$, using $x^{n+1}$, $v^{n+1}_\text{pred}$ and $Y^{n+1}_\text{pred}$.
We then compute an updated radiation field, $F^{n+1}$, that depends on $x^{n+1}$ and $Y^{n+1}_\text{pred}$ (including the new density in $\text{Hydro}^{n+1}$).

We conclude with a closing half-kick,
\begin{eqnarray}
    v^{n+1} &=& v^{n+1/2} + \frac{\Delta t}{2} a^{n+1}\\
    Y^{n+1} &=& Y^{n+1/2} + \frac{\Delta t}{2}\frac{dY}{dt}(F^{n+1},  \text{Hydro}^{n+1}).
\end{eqnarray}

Due to the symmetry of the half-kicks, the net result is a second-order estimate for all quantities at the start of step $n+1$, as demonstrated in Section~\ref{sec:predictor-corrector} below. The predicted values for the thermodynamic state are stored throughout the step, and hydrodynamics and radiative transfer are calculated once per step. 
%This second half-step is also a first-order half-kick.
%Using the predicted end state of chemistry, we compute what the radiation state will be at the end of the step:
%\begin{equation}
%    F^{n+1} = \text{Compute using } Y^\text{pred}\text{ (MATH?)}
%\end{equation}
%Or, Equations 6 and 7 of \citet{grond_trevr_2019}:
%\begin{equation}
%    I(s)^{n+1}=I(0)e^{-\tau(s,Y^\text{pred})}
%\end{equation}
%\begin{equation}
%    \tau(s, Y^\text{pred})=\int_0^s\kappa(s)\rho_b(s)Y^\text{pred}ds
%\end{equation}
%where $\rho_b(s)$ is the mass density of baryons at some path length $s$. 
%Finally, we evolve chemistry from the midpoint to the endpoint with corrector quality, using our updated endpoint RT state:
%\begin{equation}
%    Y^{n+1} = Y^{n+1/2} + \frac{\Delta t}{2}\frac{dY}{dt}\bigg|^{n+1/2}(F^{n+1},\text{Hydro}^{n+1})
%\end{equation}
%Over each timestep, we compute chemistry rates a total of three times, and solve radiation once --- the radiation state from the end of one step is re-used at the start of the next step. 
This is similar to the \textsc{arepo-rt} scheme \citep{kannan_arepo-rt_2019}, which uses a second-order Runge-Kutta variant solver (Heun's method) and treats the flux as an average of fluxes at the beginning and end of the timestep \citep{pakmor_improving_2016}. 

For individual timesteps, we follow the KDK hierarchical timestepping scheme outlined in \cite{wadsley_gasoline_2004}. 
We define a set of fixed timestep rungs, where the global simulation timestep $\Delta t$ applies for elements on rung 0, and each higher rung halves this timestep: 
\begin{equation}
\Delta t_\text{Rung} =\Delta t/2^r,
\label{eqn:rung_equation}
\end{equation}
for some integer rung $0 \leq r \leq r_\text{MAX}$.
Elements are assigned to the closest rung with a timestep shorter than their individually calculated timestep.
For each hierarchical sub-step, the procedure is the same for a single step shown above with respect to calculating new rates and updating, except that we are updating over a fraction of a step, $\delta n = 1/2, 1/4, ..., 1/2^{r_\text{MAX}}$. 
In the KDK scheme, all rungs $r' \geq r$ are synchronized and do rate updates and kicks together (with different timestep values).
However, we also need intermediate (drifted) values for inactive elements with $r' < r$ (on longer steps than the current one), as these elements affect forces and absorption for RT, etc.  For example, all elements are drifted in position together with a timestep set
by the smallest rung, $\Delta t_\text{MIN} = \Delta t/2^{r_\text{MAX}}$.
In the case of a dedicated chemistry integrator (e.g. with adaptive per-element sub-steps), we have accurate past and future chemistry states for the inactive set which operate on a larger timestep ($r' < r,\  \delta n_{\text{inactive}} > \delta n$).  We use linear interpolation for intermediate thermodynamic states and avoid any extrapolation of states,
\begin{equation}
    \label{eqn:dydt_pred}
    \frac{dY}{dt}\bigg|_{\text{pred}} = \frac{(Y^{n+\delta n_{\text{inactive}}/2}-Y^n)}{\Delta t\ \delta n_{\text{inactive}}/2}.
\end{equation}
This creates additional overhead to store these rates, but  provides values at any intermediate time within the interval and goes to the previously calculated state at the end of the interval.
%\begin{eqnarray}
%    Y_{\text{pred}}(t') &=& Y(t) + 
%    \frac{dY}{dt}\bigg|_{\text{pred}} (t'-t)
%\end{eqnarray}
The hierarchical KDK integration scheme calculates rates for all elements, including future predictions for the thermodynamic states, at the start of large steps.  It uses a different time interval $\Delta t$ as input to the chemistry integrator and thus generates valid rates, $\frac{dY}{dt}|_{\text{pred}}$, for all elements. The hierarchical structure of the integration scheme ensures that this rate is updated before it is required for new sub-steps.

%During the first/second half-step of the integrator, all elements on all rungs will step to their midpoints/endpoints. When a rung with a short timestep performs an RT update, the chemistry state of longer rungs is interpolated to that time between the start and midpoint values. 

So, in practice, the only change to the single-step scheme is that for inactive elements we solve Equation~\ref{eqn:Ypred} using their pre-calculated rates interpolated from Equation~\ref{eqn:dydt_pred}, while active elements may use the chemistry integrator.

\subsection{Radiation timestep criterion}
\label{sec:radiation_timestep_criterion}

To construct a radiation timestep criterion, we take the example of a one-dimensional hydrogen ionization front. However, the end result should apply for any radiation front.  We define a starting position $x=0$ where the flux is known, $F_\text{S}\,$ (in units of photons per unit area per unit time), and give the downstream flux, $F$, in terms of the spatially varying optical depth $\tau$,
\begin{eqnarray}
    F(x, t) &=& F_\text{S}\, e^{-\tau(x, t)},     \label{eqn:Fxt} \\
    \tau(x,t) &=& \int_0^x d\tau' = \int_0^x Y_\text{HI}(x', t) \, n_b \, \sigma \, dx',  \label{eqn:tauint}  
\end{eqnarray}
which depends on the baryon number density $n_b(x,t)$, the HI fraction, $Y_\text{HI}(x,t)$, and the effective ionization cross-section, $\sigma$.  The rate of change of $Y_\text{HI}$ is, 
\begin{eqnarray}
\frac{\partial Y_\text{HI}}{\partial t} =-F \sigma Y_\text{HI} + R\,n_b\, (1-Y_\text{HII})^2,
\label{eqn:dYdt}
\end{eqnarray}
where the recombination coefficient, $R$, depends on space and time as well (e.g. through temperature).  For the remainder of this section we omit the recombination term, so that ${d Y_\text{HI}}/{d t} \sim -F \sigma Y_\text{HI}$.
This simplifies the mathematics that follows.

We seek to accurately update the ionized column, $N_\text{HII}$, over time,
\begin{eqnarray}
\frac{dN_\text{HII}}{dt} &=& \int_0^\infty -\frac{\partial Y_\text{HI}}{\partial t}\, n_b \, d x \nonumber \\
   &=& \int_0^\infty F\, Y_\text{HI}\, n_b\, \sigma\, d x \label{eqn:dNdt} \\
   &=& F_\text{S}\, \int_0^\infty e^{-\tau} d\tau = F_\text{S}\,. \label{eqn:dNdtexact}
\end{eqnarray}
The final expression substitutes in Equation~\ref{eqn:Fxt} and shows that the expected rate is one new ion created per initial photon (per unit area) at all times.   This clean expression arises from neglecting recombination and is very useful for estimating errors.

Radiative transfer is generally expensive --- consequently, the flux is updated infrequently. We assume chemistry and other relevant state information such as temperature are updated accurately for each element on more frequent individual timesteps. Over a given time interval $\Delta t$,  we seek to control the error arising from the flux being fixed (i.e. potentially out of date with respect to the current chemistry and opacities). The approximate neutral fraction, $Y_\text{HI}^*(x,t+\Delta t)$, we get based on old flux information is,
\begin{eqnarray}
\lefteqn{Y_\text{HI}^*(x, t+\Delta t)} \nonumber \\
&=& \ Y_\text{HI}(x, t) + \frac{\partial Y_\text{HI}}{\partial t} \Delta t + \frac{1}{2} \frac{\partial^2 Y_\text{HI}}{\partial t^2} \Delta t^2 + \mathcal{O}(\Delta t^3) \nonumber \\
&=& \ Y_\text{HI}(x, t) \exp \left(- F(x, t) \sigma \Delta t\right). \nonumber \\
&=& \ Y_\text{HI,0} \exp \left(- F_\text{S}\, e^{-\tau_0} \sigma \Delta t\right).
\label{eqn:YHIapprox}
\end{eqnarray} 
Here we use asterisk ($^*$) to denote expressions extrapolated using the initial flux, at $t$.
To shorten the expressions, we have written $Y_\text{HI,0} = Y_\text{HI}(x,t)$ and $\tau_0 = \tau(x,t)$, giving $F(x,t) = F_\text{S}\, e^{-\tau_0}$.  The final expressions rely on the omission of recombination in Equation~\ref{eqn:dYdt}. 
The associated approximate column increase, following Equation~\ref{eqn:dNdt} and using Equation~\ref{eqn:Fxt}, is given by,
\begin{eqnarray}
\lefteqn{\frac{\Delta N^{*}_\text{HII}(t+\Delta t)}{\Delta t}} \nonumber \\
&=& \frac{1}{\Delta t} \int_0^\infty (Y_\text{HI}(x,t) - Y_\text{HI}^*(x, t + \Delta t))\ n_b \, dx \nonumber \\
&=& \frac{1}{\Delta t} \int_0^\infty  Y_\text{HI}(x,t)  \left(1-\exp \left(- F(x,t) \sigma \Delta t\right) \right)\ n_b \, dx \nonumber \\
&=& \frac{1}{\Delta t} \int_0^\infty Y_\text{HI,0} \left( 1-\exp \left(- F_\text{S}\, e^{-\tau_0} \sigma \Delta t\right)\right) \, \frac{d\tau_0}{\sigma} \nonumber \\
&=&  F_\text{S}\, - \frac{1}{4} F_\text{S}\,^2 \sigma \Delta t + \frac{1}{18} F_\text{S}\,^3 \sigma^2 \Delta t^2 + \mathcal{O}(\Delta t^3).
\label{eqn:kickopen}
\end{eqnarray}
This shows that using the old flux reduces the net ionization, $\Delta N_\text{HII}/\Delta t$, to linear order by an amount $\frac{1}{4} F_\text{S}\,^2 \sigma \Delta t$ compared to the true answer $F_\text{S}$ (Equation~\ref{eqn:dNdtexact}).  The relative error is  $-\frac{1}{4} F_\text{S}\,\, \sigma\, \Delta t$ per step.  

Consider the local photoionization timescale, $1/F \sigma$.  This suggests a timestep criterion that limits the relative change in atomic hydrogen fraction,
\begin{equation}
    \Delta t \leq \eta\frac{Y_\text{HI}}{|\partial Y_\text{HI}/\partial t|},
    \label{eqn:TimestepCriterion0}
\end{equation}
where $\eta$ is a factor smaller than unity we can use to control the accuracy.  For a rate of change given by the photoionization term only from Equation~\ref{eqn:dYdt}, we get
$\Delta t= \frac{\eta}{F \sigma}$.  The global minimum is $\Delta t = \frac{\eta}{F_\text{S}\,\ \sigma}$.  This bounds the relative error in $\Delta N_\text{HII}$ to be less than $\frac{1}{4} \eta$.

The second-order scheme from Section~\ref{sec:integrator} separates the update into three parts.  First is a half-kick with step $\Delta t/2$, equivalent to what has been done so far.  This contributes a column change per step, ${\Delta N_\text{HII}^\text{mid}}$ at $t+\Delta t/2$ with errors following Equation~\ref{eqn:kickopen}. 

This is followed by a prediction of the state at the step end (exactly as in Equation~\ref{eqn:YHIapprox}).  The final correction part uses the predicted state to calculate an optical depth estimate,
\begin{eqnarray}
\lefteqn{\tau^*(x, t + \Delta t) 
= \int_0^x Y_\text{HI}^*(x')\, n_b\, \sigma \, dx'} \nonumber \\
&=& \tau_0 - F_\text{S}\, \sigma \Delta t \left(1 - e^{-\tau_0}\right) + \frac{1}{4} F_\text{S}\,^2 \sigma^2 \Delta t^2 \left(1 - e^{-2\tau_0}\right) \nonumber \\ & & + \mathcal{O}(\Delta t^3),
\end{eqnarray}
where $\tau_0$ refers to the optical depth at time $t$ (Equation ~\ref{eqn:tauint}).
This in turn lets us get a flux estimate %, $F^*$, % This was expanded out and never referenced again
at the step end, which can be used to get a final corrected column change,
\begin{eqnarray}
\lefteqn{\frac{{\Delta N_\text{HII}^\text{corr}}(t + \Delta t)}{\Delta t} = \frac{{\Delta N_\text{HII}^\text{mid}}(t+\Delta t/2)}{\Delta t}} \nonumber \\
&+& \frac{1}{\Delta t} \int_0^\infty (Y_\text{HI}^*(x,t+\Delta/2) - Y_\text{HI}^\text{corr}(x,t+\Delta t))\  n_b\, dx \nonumber \\
&=& \frac{1}{2} F_\text{S}\, - \frac{1}{16} F_\text{S}\,^2 \sigma \Delta t + \frac{1}{144} F_\text{S}\,^3 \sigma^2 \Delta t^2 + \mathcal{O}(\Delta t^3) \nonumber \\
&& + \frac{1}{\Delta t} \int_0^\infty e^{-F_\text{S}\, \sigma \frac{\Delta t}{2} e^{-\tau_0}} (1-e^{-F_\text{S}\, \sigma \frac{\Delta t}{2} e^{-\tau^*}}) \frac{d\tau_0}{\sigma} \nonumber \\
&=& F_\text{S}\,  - \frac{1}{36} F_\text{S}\,^3 \sigma^2 \Delta t^2 + \mathcal{O}(\Delta t^3).
\end{eqnarray}
The first term is again the exact result, and the relative errors scale as $\Delta t^2$.  Thus, the same timestep criterion (Equation ~\ref{eqn:TimestepCriterion0}) with the second-order scheme gives relative errors in the column change, $\Delta N_\text{HII}$, to be less than $\frac{1}{36} \eta^2$.

% If our method is 2nd order then there is additional cancellation of errors.  The first half-step is as above but the second half-step should have the opposite bias (to linear order) and result in an overall scheme where the error goes as $\Delta t^2$.  This seems to come out in figure 3.  This should be reflected in what changing $\eta$ does to the error too.  Halving $\eta$ should reduced the error by $1/4$.  Fig 7 seems to show only slight better than linear behaviour with $\eta$.  So there may be some loss of accuracy with multiple timesteps (not 2nd order?)

% Space for James to add his preamble & derivation

\subsubsection{Local timestep limiter}

%Now consider a criterion we can apply on a element-by-element basis.  
The photoionization timescale criterion of Equation~\ref{eqn:TimestepCriterion0} is effective for both a continuous medium and discrete fluid elements, as it is independent of their size $\Delta x_i$. Based on this, our expression for a discrete, local timestep criterion is,
\begin{equation}
    \Delta t \leq \eta\frac{Y_\text{HI}}{|dY_\text{HI}/dt|},
    \label{eqn:TimestepCriterion}
\end{equation}
where $Y_\text{HI}$ now represents the neutral fraction for an individual element, and $\frac{Y_\text{HI}}{dt}$ is the total rate of change (including recombination).  The analysis in Section~\ref{sec:radiation_timestep_criterion} indicates useful values of $\eta$ (giving errors $\lesssim 1\%$) should be in the range $\sim 0.1-0.5$, depending how well the adaptive scheme can achieve second-order behaviour.

More generally, Equation~\ref{eqn:TimestepCriterion} applies to the rate of change of species directly linked to the opacity.  Otherwise (as noted above), our chemistry employs sub-steps according to fairly strict internal accuracy criteria. For the purposes of RT, the chemistry solver not a significant source of errors.  In our RT implementation, when a discrete fluid element chooses a timestep with Equation \ref{eqn:TimestepCriterion}, it is rounded down to the next shortest power-of-two timestep as per Equation \ref{eqn:rung_equation}.

We can express this timestep criterion more generally using other quantities of the fluid element. For neutral hydrogen with an ionization cross section $\sigma$, a single fluid element $i$ has an optical depth $\Delta\tau_i=Y_\text{HI} n_b\sigma\Delta x_i$.  So we can write,
\begin{equation}
    \frac{Y_\text{HI}}{|dY_\text{HI}/dt|}=\frac{n_b\sigma \Delta x_i Y_\text{HI}}{|n_b\sigma \Delta x_i\frac{dY_\text{HI}}{dt}|}=\frac{\Delta\tau_i}{|d(\Delta\tau_i)/dt|}.
\end{equation}
This means our criterion also represents the characteristic time to change the optical depth of a fluid element,
\begin{equation}
    \Delta t\leq\eta\frac{\Delta\tau_i}{|d(\Delta\tau_i)/dt|}.
    \label{eqn:timestep_setup}
\end{equation}
Thus, this criterion is also related how changing absorption affects downstream elements.

%We will demonstrate the effectiveness of this timestep criterion in Section \ref{sec:adaptive_timestep_test}. 
%We therefore want to define this timestep criterion based on the local quantities of the fluid elements. 

Section~\ref{sec:radiation_timestep_criterion} omitted recombination to show the basic behaviour of a one-dimensional hydrogen ionization front.  However, the rate of change $\frac{dY_\text{HI}}{dt}$ in Equation~\ref{eqn:TimestepCriterion} includes all chemistry processes that affect the state, both destruction processes like photoionization and formation processes like radiative recombination.  This means $\frac{dY_\text{HI}}{dt}$ approaches zero when $Y_\text{HI}$ goes to its equilibrium value. 
Thus, elements upstream of the ionization front that are no longer changing their opacity are effectively removed from consideration and do not require computational effort even if their flux remains large.

%With both formation and destruction of $\text{HI}$ included, $\frac{dY_\text{HI}}{dt}\rightarrow 0$ at equilibrium. %This behaviour is critical, as it prevents our criterion from choosing short timesteps when the chemistry state (and thus the optical depth) is not changing. 
%So, the timestep chosen at equilibrium via Equation~\ref{eqn:TimestepCriterion} will be long, even if the absolute flux received by that fluid element is large. 

The timestep criterion also handles changes in the incoming flux, $F$.  If the flux changes, the element is no longer at equilibrium, and  Equation~\ref{eqn:TimestepCriterion} immediately shortens the timestep.  In general, this may require a low-order wake-up for elements on very long steps (see Section~\ref{sec:nonlocal}).

%In the case where the gas becomes highly ionized and $Y_\text{HI}\rightarrow 0$, the code is prevented from choosing a timestep of $\Delta t=0$ because the chemistry solver imposes a minimum abundance fraction of $Y_i\sim10^{-13}$ on any ionization state $i$. So, gas at equilibrium will choose the largest possible timestep, even if it is ionized.

\begin{figure}[h!tb]
    \centering
    \includegraphics[width=1.0\linewidth]{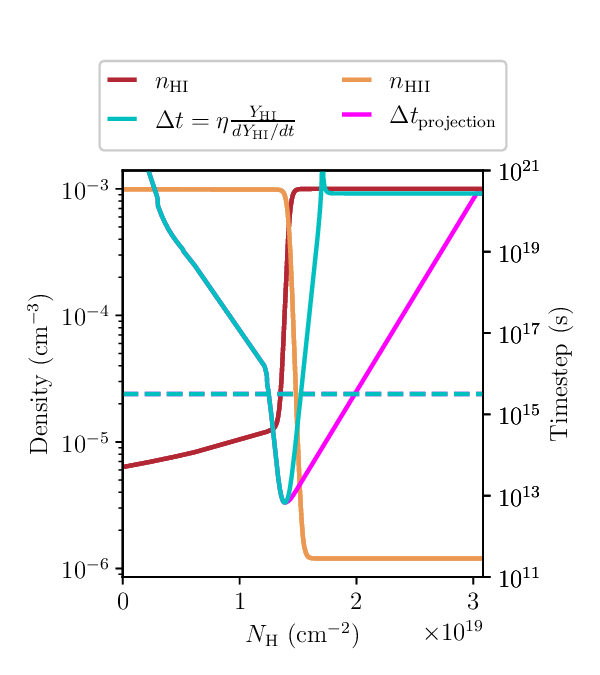}
    \caption{A non-equilibrium simulation of a hydrogen ionization front after 100 Myr of evolution, with timestep choices shown. Neutral hydrogen density is shown in red and ionized hydrogen density in orange. Timesteps chosen using the adaptive timestep method from Equation~\ref{eqn:TimestepCriterion} are shown in cyan, and timesteps with the non-local projection from Section~\ref{sec:nonlocal} applied are shown in magenta. The minimum timestep chosen is at $N_\text{H}\sim1.387\times10^{19}\text{ cm}^{-2}$, from gas in the ionization front with a neutral fraction of about 10\%. The dependence of Equation~\ref{eqn:TimestepCriterion} on $Y_\text{HI}$ means that the smallest timestep is not necessarily chosen by gas which is fully neutral. The maximum global timestep (100 Myr, the total time for which this slab was simulated) is shown with the dashed line. Gas that chooses a longer timestep is limited to this global timestep.}
    \label{fig:timestep_criterion_selection}
\end{figure}

The distribution of timesteps indicated by an evolving ionization front is is illustrated in Figure~\ref{fig:timestep_criterion_selection}. % With the minimum timestep chosen before the middle of the front (ie. NOT when YHI = 0.5, it happens earlier.
Material upstream of the front evolves on longer timescales and has a limited effect on the flux computed within the front, which is still accurately integrated via the local criterion. 
On the other hand, material downstream from the front will generally have longer steps due to the reduced flux.  However, the opacity of elements upstream from them (i.e. elements currently or soon to be in the front) can be changing more rapidly. Section~\ref{sec:radiation_timestep_criterion} indicates that the error is only well constrained when the timesteps are closely linked to changes in the total optical depth, $\tau$, not just the local value per element, $\Delta \tau_i$. 
In the following section, we will extend our timestep criterion to control the error of downstream elements. 
%We address this issue in the following section.

\subsubsection{Non-local timestep limiter}
\label{sec:nonlocal}

\begin{figure}[h!tb]
    \centering
    \includegraphics[width=1.0\linewidth]{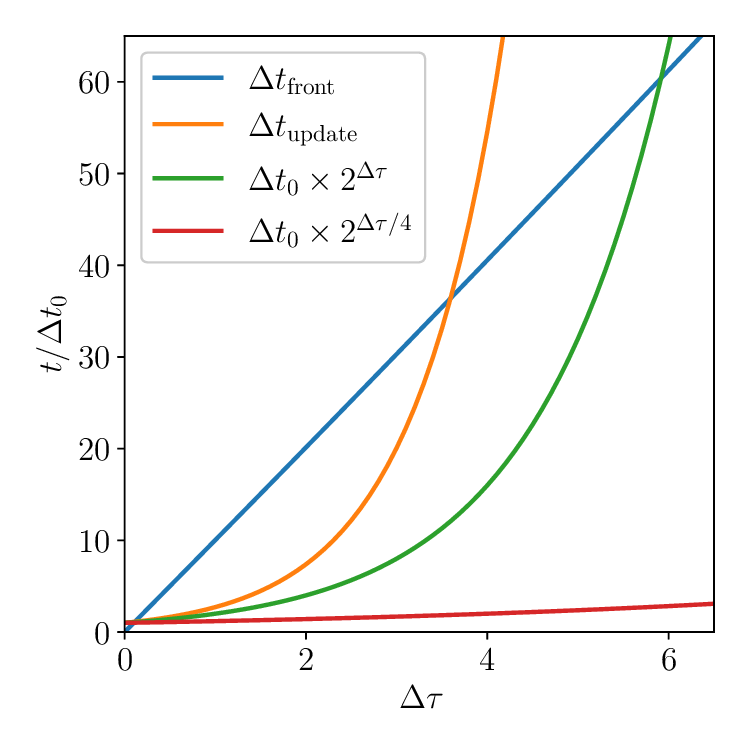}
    \caption{Equations \ref{eqn:timestep_fn_of_tau_1} and \ref{eqn:timestep_fn_of_tau_2}: the time it takes the front to progress through some depth $\Delta\tau$ (blue curve) vs. the time until that depth updates given that it chooses timesteps based on Equation \ref{eqn:TimestepCriterion} (orange curve). Gas at a depth $\Delta\tau$ will update before the front arrives so long as $\Delta t_\text{update} < \Delta t_\text{front}$. Both times are measured relative to the timestep at the ionization front $\Delta t_0$. We also demonstrate the effect of applying our non-local limiter (Equation \ref{eqn:non-local_limiter_effect}) with $\tau_\text{lim}\sim 1$ (green curve) and $\tau_\text{lim}\sim 4$ (red curve). The non-local limiter forces more gas to update before the front reaches that depth.}
    \label{fig:update_vs_front}
\end{figure}

The local timestep criterion (Equation \ref{eqn:TimestepCriterion}) is minimized at the ionization front, roughly where the photoionization rate is highest (see Figure~\ref{fig:timestep_criterion_selection}). As a general rule, this point and all upstream elements control their own flux via changes to their own optical depth and are well served by Equation~\ref{eqn:TimestepCriterion}.  Gas deeper into the cloud is neutral (highly absorbing), so the intensity of radiation will drop off exponentially with depth and Equation~\ref{eqn:TimestepCriterion} thus allows long timesteps (as shown by the cyan curve in Figure~\ref{fig:timestep_criterion_selection}).  This raises two issues which must be addressed.
Firstly,  downstream of the front the flux change is mostly due to upstream changes (in optical depth), not that of the current element. So, long timesteps chosen by local properties are not representative of the total change in optical depth.  Secondly, the ionization front could reach these deeper fluid elements before their next update, as timestep choices grow exponentially with depth whereas the initial expansion of the front is roughly linear with depth (see Figure \ref{fig:update_vs_front} and discussion below).

We can address the first issue with reference to Section~\ref{sec:radiation_timestep_criterion}, which showed that a global timestep set by $1/F\sigma$ is sufficient to control errors in the overall ionization rate.  Because upstream elements now go to equilibrium, the relevant flux is that at the radiation front, so the timestep there, $\Delta t \sim \frac{\eta}{F \sigma}$, is sufficient to control overall errors.   We can propagate this step choice downstream to cells experiencing significant ionization.  
In addition, as the flux is declining strongly with optical depth as $\exp(-\tau)$, a sharp step correction should only be needed over an optical depth of order $1-4$, and the timestep can be allowed to increase beyond that (similar to the magenta curve in Figure~\ref{fig:timestep_criterion_selection}).

Secondly, we must ensure that timesteps chosen by deeper fluid elements are small enough to allow them to update before the ionization front reaches them.  
This process is similar to the criterion developed by \citet{saitoh_necessary_2009} for the hydrodynamic timesteps of cold fluid elements next to hot neighbours or oncoming shocks.  
For RT, we find that both issues can be addressed with a single framework based on extending the front timestep downstream.

To motivate a specific form for this limiter, we examine how far the ionization front will travel into the slab in a given time, and compare that to the timesteps chosen by fluid elements downstream of the front. If the ionization front will reach a fluid element before its next update, we need to enforce a shorter timestep upon that element so that it updates on time. In practice, it is not enough to wake up a fluid element right when the front arrives. The element needs to have taken multiple steps before the front reaches it, so that it can evolve correctly as the radiation state changes. However, comparing to the front's arrival time will at least give us an upper bound on the timestep size, and we can tune the timestep criterion from there.

Analogous to Equation 5 of \citet{iliev_cosmological_2006}, the position of an HII-region's ionization front in a slab geometry is given by
\begin{equation}
    x(t)=x_\text{eq}(1-e^{-t/t_\text{rec}}),
\end{equation}
where $t_\text{rec}=\frac{1}{\alpha_B(T)n_\text{H}}$ is the recombination time and $x_\text{eq}$ is the depth of the ionization front once equilibrium is reached. This equilibrium depth can be obtained by balancing the incident photoionization rate on the slab with the total number of recombinations that occur per-unit-area in the ionized region, yielding:
\begin{equation}
    x_\text{eq}=\frac{\zeta_\star}{n_b^2\alpha(T)\sigma}=\frac{\zeta_\star}{n_b\sigma}t_\text{rec},
    \label{eqn:equil_size}
\end{equation}
where $\zeta_\star$ is the photoionization rate at the start of the slab. We define $x_0$ to be the current position of the ionization front at a time $t_0$, so that it has travelled through a total optical depth $\tau_0=n_b\sigma_\text{HI}x_0$ of neutral $\text{HI}$ to reach this point. The change in the front's position $\Delta x$ after some time interval $\Delta t$ is given by
\begin{equation}
    \Delta x = \frac{\zeta_\star}{n_b\sigma}t_\text{rec}(1-e^{-(t_0+\Delta t)/t_\text{rec}})-x_0,
\end{equation}
which we can re-normalize to find the the depth $\Delta\tau$ that the front will travel through in some time interval $\Delta t$:
\begin{equation}
    \Delta\tau_\text{front}=\zeta_\star t_\text{rec}e^{-t_0/t_\text{rec}}(1-e^{-\Delta t/t_\text{rec}}).
    \label{eqn:front_depth}
\end{equation}

Meanwhile, fluid elements downstream from the ionization front choose timesteps based on Equation \ref{eqn:timestep_setup}. Assuming this gas is fully neutral, the timestep chosen by these elements should increase exponentially ($\propto e^\tau$) since the photoionization rate attenuates as $e^{-\tau}$:
\begin{eqnarray}
    \Delta t(\Delta \tau)&=&\eta\frac{\Delta \tau}{n_b\sigma x|dY_\text{HI}/dt|}\\
    &\approx&\eta\frac{\Delta\tau}{\Delta\tau(\zeta_0 e^{-\Delta\tau})}\\
    \Delta t(\Delta\tau)&=&\frac{\eta}{\zeta_0}e^{\Delta\tau}.
    \label{eqn:timestep_depth_derivation}
\end{eqnarray}
Note that here we approximate the rate of change of $Y_\text{HI}$ as $\frac{dY_\text{HI}}{dt}\approx Y_\text{HI}\zeta_0e^{-\Delta\tau}$. Gas near the ionization front will not be in photoionization equilibrium, so photoionization will be the dominant contributor to this rate of change. $\zeta_0=\zeta_\star e^{-(1-x_\text{ion})\tau_0}$ is the photoionization rate at the ionization front, and $x_\text{ion}$ is the ionization fraction in the preceding ionized region (HII region). We multiply $\tau_0$ by $(1-x_\text{ion})$ to obtain the current optical depth through the ionized region of the slab --- recall that here, $\tau_0$ represents the total optical depth of neutral gas that the ionization front \textit{has} passed through in its evolution, rather than the current optical depth between the start of the slab and the front. We can re-arrange Equation \ref{eqn:timestep_depth_derivation} and substitute Equation \ref{eqn:equil_size} in place of $\tau_0$ to establish what depth beyond the ionization front will be updated within a given time interval $\Delta t$:%get the depth from the ionization front that will be updated within a given time:
\begin{equation}
    \Delta\tau_\text{update}=\ln\big(\frac{\zeta_\star\Delta t}{\eta}\big)-(1-x_\text{ion})\zeta_\star t_\text{rec}(1-e^{-t_0/t_\text{rec}}).
    \label{eqn:update_depth}
\end{equation}
This can be compared against Equation \ref{eqn:front_depth} to establish whether resolution elements at a given depth $\Delta\tau$ will update before the ionization front reaches them.

We therefore need to find the depth at which Equations \ref{eqn:front_depth} and \ref{eqn:update_depth} intersect. Beyond this depth, the ionization front will reach the gas before it next updates, so the timesteps of these elements will need to be shortened. We make this comparison at $t_0=0$ because that is when the ionization front is moving fastest. A criterion that satisfies the $t_0=0$ case will satisfy all other cases. First, we invert Equations \ref{eqn:front_depth} and \ref{eqn:update_depth} for time as a function of depth, so that we can solve for the depth $\Delta\tau$ where the intersection occurs:
\begin{eqnarray}
    \label{eqn:timestep_fn_of_tau_1}
    \Delta t_\text{front}&=&-t_\text{rec}\ln\bigg(1-\frac{\Delta\tau}{\zeta_\star t_\text{rec}e^{-t_0/t_\text{rec}}}\bigg)\\    \label{eqn:timestep_fn_of_tau_2}
    \Delta t_\text{update}&=&\frac{\eta}{\zeta_\star}e^{\Delta\tau}e^{(1-x_\text{ion})\zeta_\star t_\text{rec}(1-e^{-t_0/t_\text{rec}})}.
\end{eqnarray}
We illustrate these two expressions in Figure \ref{fig:update_vs_front}. We can simplify these equations by taking $t_0=0$, and performing a Taylor expansion of $\ln(1-x)\approx -x$:
\begin{eqnarray}
    \label{eqn:front_linear_approx}
    \Delta t_\text{front}&\approx&\frac{\Delta\tau}{\zeta_\star}\\
    \Delta t_\text{update}&\approx&\frac{\eta}{\zeta_\star}e^{\Delta\tau}.
\end{eqnarray}
It is important to note that Equation~\ref{eqn:timestep_fn_of_tau_1} will eventually approach an asymptote as the front reaches its equilibrium size (Equation \ref{eqn:equil_size}), so the expansion of the front is not linear at all depths. The linear approximation of Equation \ref{eqn:front_linear_approx} is appropriate here because $\Delta\tau\ll\zeta_\star t_\text{rec}$; typical values include $\zeta_\star t_\text{rec}\sim100$, while $\Delta\tau\sim 10$. To find the depth $\Delta\tau$ at which the front catches up to the timestep updates, we set $\Delta t_\text{front}=\Delta t_\text{update}$ and obtain:
\begin{equation}
    \label{eqn:roots_for_intersect}
    \eta e^{\Delta\tau}-\Delta\tau = 0.
\end{equation}
This equation only has real roots for $\eta<1/e\sim0.368$. When $\eta=1/e$, the one root is at $\Delta\tau=1$. In our tests, we choose to use a factor of $\eta\sim0.1$, for which the roots are $\Delta\tau\sim0.11$ and $\Delta\tau\sim 3.57$. The smaller root represents the region of gas that the front moves through before one update is taken --- timesteps are discrete, so an update cannot occur until $t/\Delta t_0\geq1$. These are the fluid elements right next to the ionization front. The timesteps chosen by these elements are acceptable so long as the intersection between the curves occurs at $\Delta\tau < \Delta\tau_\text{cell}$, meaning that the parameter $\eta$ is small enough so that the front takes multiple timesteps to progress through one fluid element. %In Figure \ref{fig:update_vs_front}, our fluid elements have a size of $\tau_\text{cell}\sim0.2$, and the first intercept ($\Delta\tau\sim0.11$) is smaller than this value. 
The larger of these two roots, $\Delta\tau\sim 3.57$, is the important one for our timestep projection. Gas beyond this depth will not update before the front reaches it, so the timestep chosen by this gas needs to be reduced. 

Explicitly, this comparison shows that there is some depth downstream from the front beyond which Equation \ref{eqn:TimestepCriterion} no longer wakes up gas in time. This justifies the need for a non-local limiter, as deep gas has no way of knowing that the front is approaching based on its own local properties. That information must be delivered by some leading cell. % delivered, transmitted, projected, sent... the leading cell has to send the info to the deeper cell...

%Concerning the smaller root: The update curve is initially larger than front curve because the updates are discrete; cannot have a timestep that is 0 seconds long. So the front will always move through the [{immediately next}] fluid element within one timestep. This is ok so long as the first intersection point occurs at $\Delta\tau < \Delta\tau_\text{cell}$, meaning that the parameter $\eta$ is small enough so that the front takes multiple timesteps to progress through one fluid element. That is literally the definition of $\eta$: take multiple timesteps to become fully ionized. So, the local timestep criterion handles this first intercept/root. In Figure \ref{fig:update_vs_front}, our fluid elements have a size of $\tau_\text{cell}\sim0.2$, and the first intercept ($\Delta\tau\sim0.11$) is smaller than this value, meaning more than one timestep is required for the front to pass through the first fluid element.

Our non-local timestep projection forces all fluid elements out to some depth $\tau_\text{lim}$ past the ionization front onto the same timestep rung. Beyond this depth, gas is allowed to descend to the next rung, which has a factor of two longer timestep. This restriction is applied for another $\tau_\text{lim}$, and the process repeats until rung 0 is reached. Since each rung descended increases the timestep by a factor of two, the timestep chosen by gas at some depth $\Delta\tau$ beyond the ionization front follows an exponential expression:
\begin{equation}
    \label{eqn:non-local_limiter_effect}
    \Delta t =\Delta t_0\times 2^{\Delta\tau/\tau_\text{lim}}.
\end{equation}
We compare this to Equations \ref{eqn:timestep_fn_of_tau_1} and \ref{eqn:timestep_fn_of_tau_2} in Figure~\ref{fig:update_vs_front}. This equation exhibits a similar form to Equation \ref{eqn:timestep_fn_of_tau_2}, but flattened by $\tau_\text{lim}$ so that more updates occur before the front arrives. %This non-local limiter forces the intersection of timestep update with the front's arrival to occur at a deeper depth/later time, which ensures that the gas can evolve correctly before it is reached by the front.
We propose that $\tau_\text{lim}\sim4$ is a suitable limiter, as this forces all cells before the second intercept ($\Delta\tau\sim3.57$) onto the same timestep. This ensures that the evolution of the ionization front is resolved correctly, and deeper cells have more opportunities to update their timestep choices before the front reaches them. We will verify this choice in Section~\ref{sec:timestep_limiter_tests}. 
%Early in the simulation ($t_0\sim 0$), this flattened update curve will still intersect the front curve, but since this intersection is delayed there are opportunities for the deeper gas to adjust their timestep choices at a later time. We examine different choices of $\tau_\text{lim}$ in Section~\ref{sec:timestep_limiter_tests}.

\section{Numerical Tests} \label{sec:results}
% Goal of this section: 1. demonstrate that our method is successful at reproducing cases which the iterative methods can solve, and 2. demonstrate that the overall cost of our method is acceptable

\subsection{Testing the scaling of time integration} \label{sec:predictor-corrector}

To demonstrate that our predictor-corrector integration scheme for radiation and chemistry exhibits second-order scaling, we simulate the ionization of a one-dimensional slab of pure hydrogen without recombination. We perform multiple runs with different timesteps to test how the error scales with timestep size. This slab has a thickness of $10^{-3}\text{ pc}$, a density of $10^3\text{ cm}^{-3}$, and consists of 100 gas fluid elements. These parameters were chosen so that each element is optically thin to ionizing radiation when fully neutral, with $\tau_\text{cell}\sim0.2$, but the total slab is initially optically thick, with $\tau_\text{slab}\sim 20$.

For this test, the recombination of $\text{HII}+e^{-}\rightarrow\text{HI}+\gamma$ was disabled, so the amount of ionized hydrogen in the slab increases linearly with time. Neutral hydrogen is assumed to have a monochromatic ionization cross-section of $\sigma_{13.6\text{ eV}}=6.30\times10^{-18}\text{ cm}^{2}$. The slab is exposed to a monochromatic 13.6 eV flux of $4.04432\times10^{-7}\text{ photons/cm}^2\text{/s}$, which we expect to ionize $50\%$ of this slab in 400 yr. 
So, the slab was simulated for a duration of 400 yr, with multiple runs of decreasing timestep from 80 yr down to 0.01 yr. As the timestep decreases, the simulation converges on the expected solution of $\sim50\%$ ionized gas.
For each choice of timestep, the simulation was run using both the new predictor-corrector integration scheme and the previously used Euler method. We then compared the resulting total column density of ionized hydrogen to the fiducial value for this setup, and plotted the error between the real and fiducial solution with an $L^2$ norm:
\begin{equation}
    L^2=\sqrt{\frac{1}{N_\text{cells}}\sum_{i=1}^{N_\text{cells}}\big(\log_{10}(f_{\text{HII,fid,}i}) - \log_{10}(f_{\text{HII,sim,}i})\big)^2}%\bigg)^{1/2}
    \label{eqn:L2Norm}
\end{equation}
% Factoring in Ncells makes equation easier to format, difficult to read: L^2=\Bigg(\sum_{i=1}^{N_\text{cells}}\frac{\big(\log_{10}(f_{\text{HII, fid, }i}) - \log_{10}(f_{\text{HII, sim, }i})\big)^2}{N_\text{cells}}\Bigg)^{1/2}
%
% Normalized linear norm:
%\begin{equation}
%    L^2=\bigg(\frac{1}{N_\text{slab}}\sum_{i=1}^{N_\text{cells}}(\f_{\text{HII, fid, }i} - f_{\text{HII, sim, }i})^2N_i\bigg)^{1/2}
%    \label{eqn:L2Norm}
%\end{equation}
where $N_\text{cells}$ is the total number of cells used in the simulation, $f_{\text{HII, fid, }i}$ is the value for the $\text{HII}$ fraction in this cell $i$ from the fiducial solution, and $f_{\text{HII, sim, }i}$ is the $\text{HII}$ fraction in cell $i$ from the simulation. We use a $\log$ $L^2$ norm in order to quantify the accuracy of the solution even when the absolute value of the HII fraction is small.  It can be several orders of magnitude smaller at the end of the ionization front. % { motivate the log norm}

\begin{figure}[h!tb]
    \centering
    \includegraphics[width=1.0\linewidth]{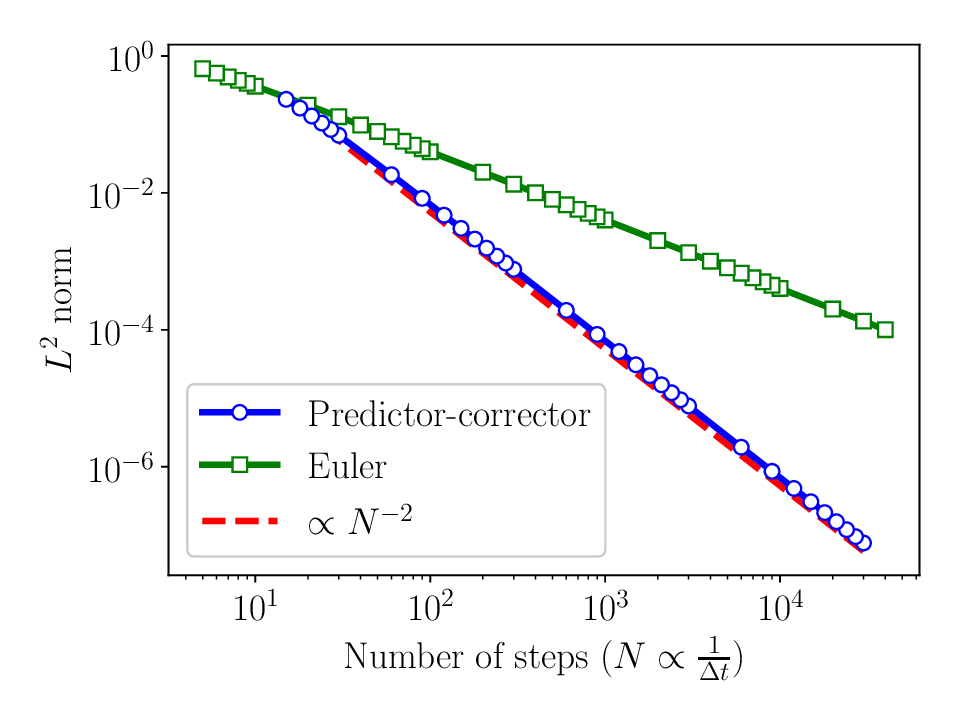}
    \caption{Convergence test for our predictor-corrector radiative transfer solver in blue, compared to an Euler solver in green. Using one-dimensional slab tests, we obtained the total ionized column density of the slab for each choice of timestep, and compared to the fiducial solution to obtain an $L^2$ norm: at the leftmost point, 5 steps were used to solve the ionization of the slab, and at the rightmost point, 40000 steps were used. These curves follow the expected behaviour of each method: for the first-order Euler solver, the error scales linearly with $\Delta t$, while for the second-order predictor-corrector solver, the error scales as $\Delta t^2$.}
    \label{fig:timestep_error}
\end{figure}

%motivate using chemistry evaluations as a measure -- in particular it is exactly equivalent to total steps I think.  In particular, we want a metric that should carry over to 3D codes.  We can also link it to flux estimates I think.  That might be even better to focus on.
The results of this comparison are presented in Figure~\ref{fig:timestep_error}, which shows that our new predictor-corrector implementation exhibits second-order scaling, while the previously used Euler integration is only first-order. More precisely, the predictor-corrector method has a slope of $-1.98$, while the Euler method has slope $-0.98$.
These scalings are close to the ideal slopes for second-order and first-order scaling respectively, with some remaining systematic discrepancy that comes from numerical error in this setup. 

\subsection{Str\"omgren non-equilibrium test} \label{sec:adaptive_timestep_test}

%I assume the non-local limiter was used here.  This is out of place if you haven't yet confirmed the appropriate choice for that limiter.

The purpose of this test is to demonstrate the effectiveness of the adaptive timestep method in obtaining a non-equilibrium solution for an evolving ionization front, and to examine how the pre-factor $\eta$ on the timestep criterion controls the error of the solution obtained with the adaptive timestep. 
Here, we evolve a Str\"omgren slab to a time of 100 Myr, which is $\sim20\%$ of the  %recombination
time necessary to reach equilibrium \citep{iliev_cosmological_2006}. This is analogous to the Str\"omgren sphere setup from \citet{iliev_cosmological_2006} but converted to a slab geometry instead of a sphere. Instead of a luminosity for a central source, we chose a monochromatic flux at 13.6 eV of $6330\text{ photons/cm}^2\text{/s}$. This is roughly equivalent to the flux passing through a spherical surface of radius ${r_s}/\sqrt{2}$ around the source from the Iliev test (where $r_s$ is the Str\"omgren radius). %because flux drops off as 1/r^2, this should be ~twice the flux at the edge of the str\"omgren sphere. Looking for something characteristic
This slab is pure hydrogen with a number density of $10^{-3}\text{ cm}^{-3}$. This test uses a simplified chemistry network, so the only processes involved are hydrogen recombination ($\text{HII}+e^-\rightarrow\text{HI}+\gamma$) and photoionization ($\text{HI}+\gamma_\text{13.6 eV}\rightarrow\text{HII}+e^-$). Recombination uses an isothermal rate coefficient of $\alpha_\text{HII}=2.59\times10^{-13}\text{ cm}^3\text{s}^{-1}$, and again we use a hydrogen ionization cross-section of $\sigma_{13.6\text{ eV}}=6.30\times10^{-18}\text{ cm}^{2}$.
We compare solutions computed with a fixed timestep throughout the volume against solutions computed using our adaptive timestep method for different pre-factors $\eta$ (Equation~\ref{eqn:TimestepCriterion}).

\begin{figure}[h!tb]
    \centering
    \includegraphics[width=1.0\linewidth]{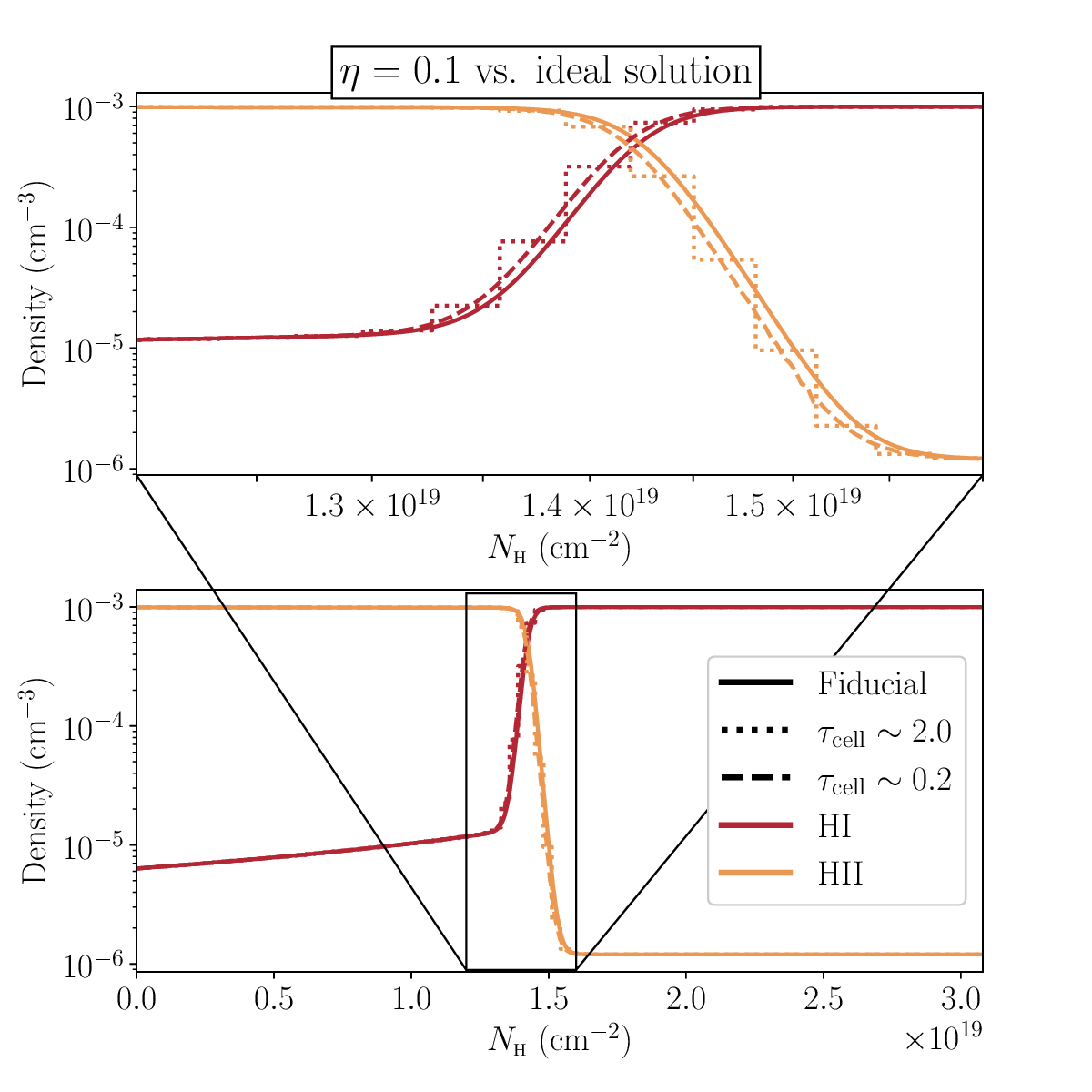}
    \caption{The non-equilibrium Str\"omgren test at 100 Myr of evolution. The top panel shows a zoom-in of the ionization front, while the bottom panel shows the full solution. The solid line shows the fiducial solution, computed with $\tau_\text{cell}\sim0.2$ (1000 cells) and a fixed timestep of 0.01 Myr (10,000 steps). The dashed line and dotted lines both show solutions using the adaptive timestep with a pre-factor of $\eta=0.1$. The steps for the dotted line illustrate the size of each cell at the lower resolution of $\tau_\text{cell}\sim2.0$ (100 cells).}
    \label{fig:Stromgren_ionization_front}
\end{figure}

\begin{figure}[h!tb]
    \centering
    \includegraphics[width=1.0\linewidth]{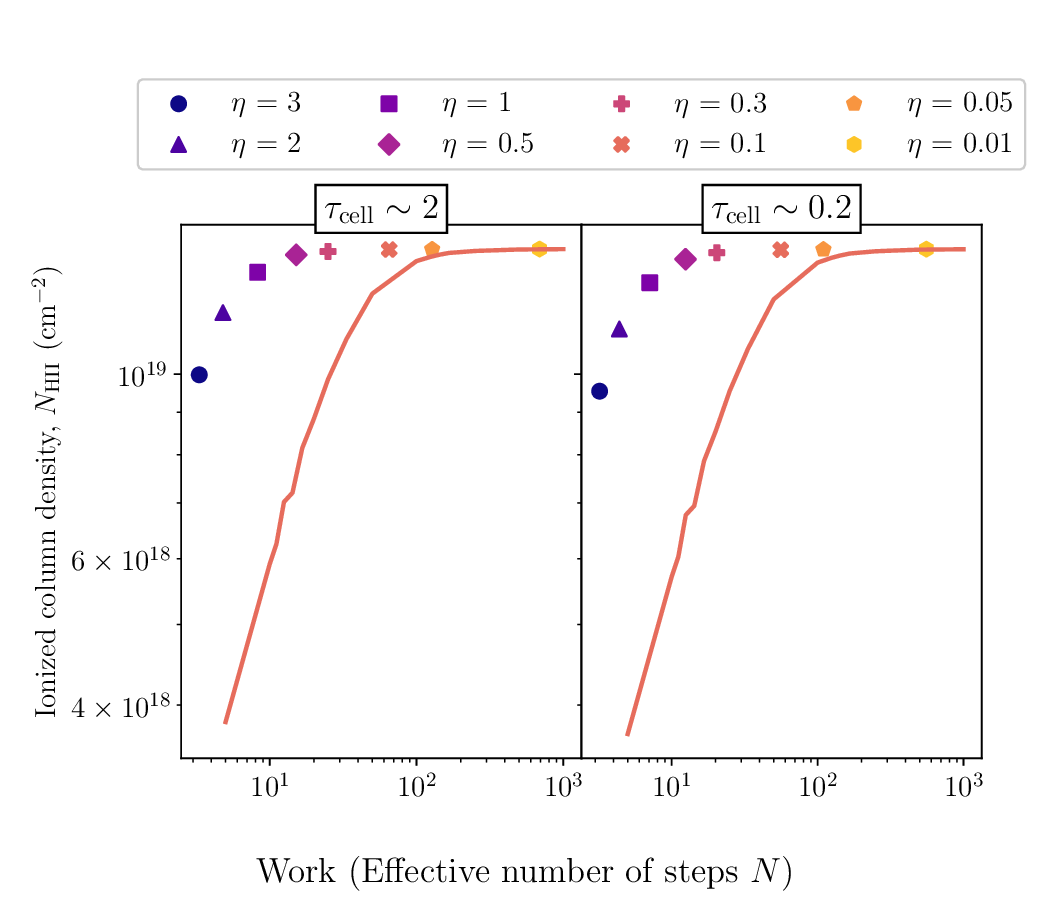}
    \caption{The total column density of ionized hydrogen for our Str\"omgren slab at 100 Myr is plotted against the number of chemistry calls taken in each simulation. The left plot shows the results for a 100-cell slab (where $\tau_\text{cell}\sim2$), while the right plot is for a 1000-cell slab ($\tau_\text{cell}\sim0.2$). The solid line shows the trend when a fixed timestep is used, where a larger number of chemistry calls corresponds with using a smaller fixed timestep. The scatter points show the results from the adaptive timestep method at different choices of pre-factor $\eta$. When an insufficient timestep is used, the resulting simulation always systematically underestimates the total ionized column density.}
    \label{fig:StromSlabNHII}
\end{figure}

\begin{figure}[h!tb]
    \centering
    \includegraphics[width=1.0\linewidth]{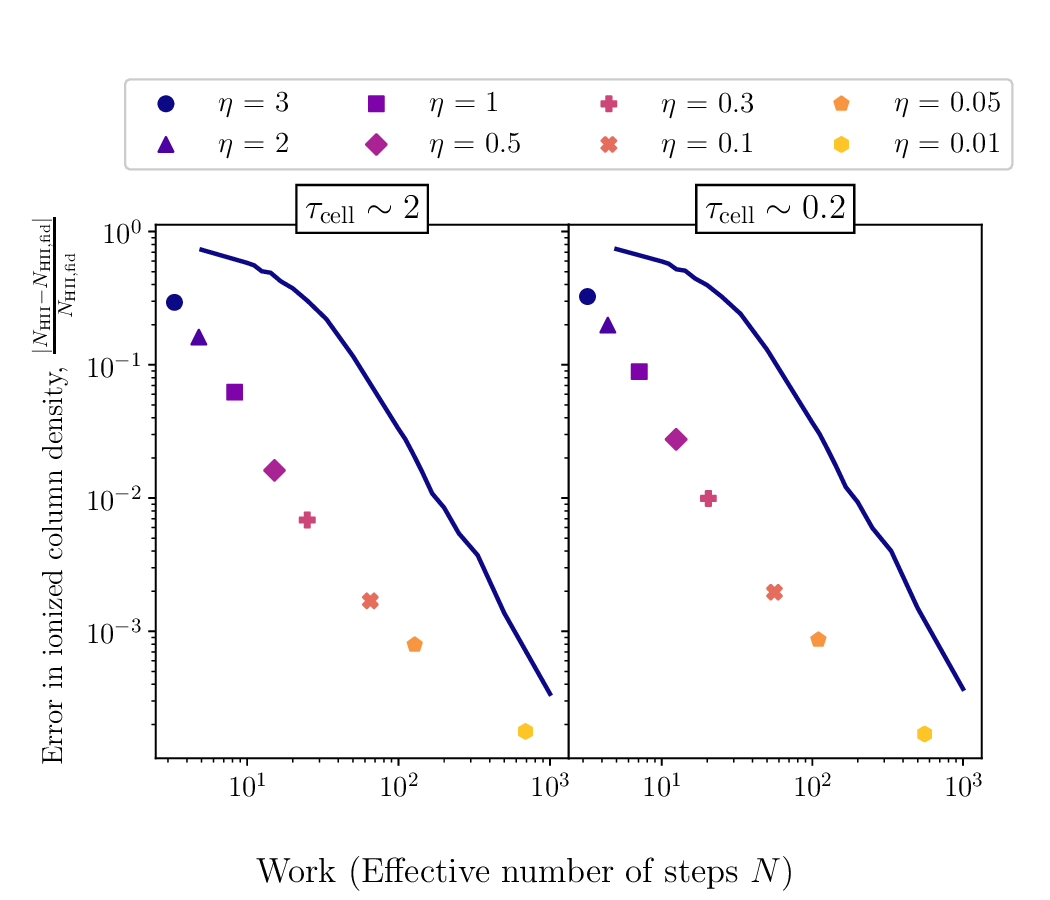}
    \caption{Similar to Figure \ref{fig:StromSlabNHII}, this plot shows error in the total column density of ionized hydrogen compared to the fiducial solution. The adaptive timestep method generally converges on the fiducial solution with fewer chemistry computations overall compared to the fixed timestep method.}
    \label{fig:StromSlabNHII_LinError}
\end{figure}

\begin{figure}[h!tb]
    \centering
    \includegraphics[width=1.0\linewidth]{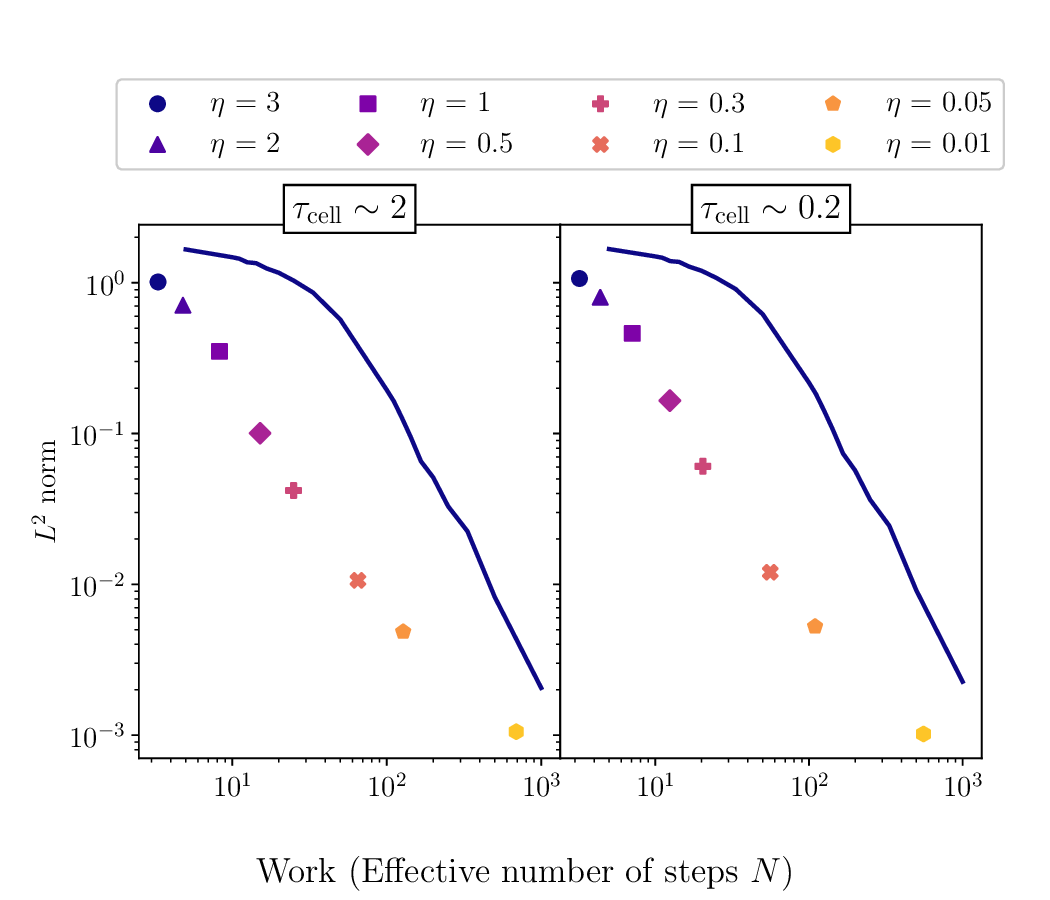}
    \caption{Similar to Figure \ref{fig:StromSlabNHII_LinError}, but this time comparing the $L^2$~norm of each simulation to the fiducial solution. The solid line shows the norm for fixed timestep cases, while the scatter points show the adaptive timestep solutions with different pre-factors $\eta$. %The left plot shows the results for a 100-cell slab (where $\tau_\text{cell}\sim2$), while the right plot is for a 1000-cell slab ($\tau_\text{cell}\sim0.2$). % Omit so long as we reference back to previous figures
    The adaptive timestep solutions are capable of achieving a more accurate result with less work, and the error for the adaptive timestep case scales slightly more than linearly with the choice of pre-factor $\eta$. By comparing the amount of work required to achieve a given accuracy ($L^2$ norm), we see that the adaptive timestep requires up to 10 times less work than the fixed timestep.}
    \label{fig:StromSlabErrorCombined}
\end{figure}

We perform this test for two different resolutions: optically thick fluid elements with $\tau_\text{cell}\sim 2$, and optically thin elements with $\tau_\text{cell}\sim 0.2$, as shown in Figure \ref{fig:Stromgren_ionization_front}. For the fixed timestep case, we vary the timestep from 20 Myr~(5 steps) down to 0.1 Myr (1000 steps). For the adaptive timestep cases, we vary our pre-factor from $\eta=3$ down to $\eta=0.01$, and let our timestep criterion choose appropriate timesteps for each element, with a maximum global timestep of 100 Myr (the total simulation time). The results of these tests are shown in Figures \ref{fig:StromSlabNHII}, \ref{fig:StromSlabNHII_LinError}, and \ref{fig:StromSlabErrorCombined}. Figure \ref{fig:StromSlabNHII} shows the total ionized column density obtained for each test case, while Figure \ref{fig:StromSlabNHII_LinError} and Figure \ref{fig:StromSlabErrorCombined} show how the error of each case (in total column or as the $L^2$ norm, respectively) varies with decreasing pre-factor $\eta$ or increasing number of steps. Here, the effective number of steps is the sum  of all steps taken by all fluid elements, divided by the total number of elements.

%{why is average interesting here?  What points should be included in the average given that some $\eta$ choices are not worth using} % Well... if I just quote the max slope of -1.7 between points 0.5 and 0.1, what about the rest of the points? Quoting both of the slopes gives us something to compare to. The slope flattens off at the start (eta too large, not accurate enough), and flattens off at the end (eta too small, diminishing returns, wants to join the fixed timestep line).

Figure \ref{fig:StromSlabNHII} demonstrates that the solution underestimates
the total ionized column density when an insufficient timestep is used.   Figure~\ref{fig:StromSlabNHII_LinError} shows the error in the total column density of ionized hydrogen, whereas Figure~\ref{fig:StromSlabErrorCombined} shows the error as an $L^2$ norm in the ionized hydrogen at each depth through the slab, as per Equation \ref{eqn:L2Norm}.  
The fixed timestep errors (lines in the figures) rapidly converge on the second-order trend (slope $-2$) as soon as the error drops below $\mathcal{O}(0.5)$.  This shows that the behaviour with recombination included is essentially the same as that estimated for ionization alone in Section~\ref{sec:radiation_timestep_criterion}.   In addition, the expected behaviour for the column error is directly reflected in the error in the full solution at all points.  Thus our timestep criteria effectively controls local errors as well.
%This demonstrates that the column criterion is effectively equivalent to an L2 norm -- our approach controls the local error at each point as well.

Comparing the fixed timestep to the adaptive timestep 
points in Figure~\ref{fig:StromSlabErrorCombined}, we see that adaptivity achieves a power-law slope of $\sim -1.7$ rather than $-2$ for $\eta\sim 0.1-0.5$ for both the $\tau_\text{cell}\sim2$ and $\tau_\text{cell}\sim0.2$ cases. 
This is to be expected as high frequency parts of the solution are relying partly on predicted (first-order) quantities such as the opacities of long timestep neighbours.  

%Importantly, the adaptive timestep method can achieve a desired accuracy with around 10 times less work than the fixed timestep.  
%Comparing the scaling of these two methods indicates that the adaptive timestep method does not achieve second-order scaling with $\eta$. %This is to be expected: the integrator is second-order, but here we are measuring scaling with the pre-factor $\eta$. 
%From Equation \ref{eqn:TimestepCriterion}, we know $\Delta t$ scales linearly with $\eta$, and since our integration scheme is second-order, we might expect the error in our adaptive timestep solution to scale as $\eta^2$. Our results here suggest that this is not the case; the error only scales as $\Delta t^2$ when all elements choose the same timestep, but when an adaptive timestep is used, elements away from the ionization front choose longer timesteps and incur slightly more error. So, the scaling with $\eta$ lands between first-order and second-order, with a slope of $-1.7$ at best. 

A key takeaway is that the adaptive timestep is capable of achieving a set accuracy with one tenth the work of the fixed timestep solution.   We prefer values of $\eta\sim0.1$, achieving errors around 1\%.  Beyond this we see diminishing returns for adaptive timesteps.  The left and right panels of Figure \ref{fig:StromSlabErrorCombined} illustrate that the relative error achieved at a given $\eta$ is not sensitive to the spatial resolution.  We attribute this to the optically thick correction (Equation~\ref{eqn:otcorrection}).

% Slopes from np.polyfit, error from sqrt(covariance matrix) obtained from polyfit (more precise than reasonable)
% Slope 100: -1.33 \pm 0.07
% Slope 1000: -1.39 \pm 0.06
% Slope fixed timestep, lower half: -0.40 \pm 0.05
% Slope fixed timestep, upper half: -1.95 \pm 0.03

%From Figure \ref{fig:Stromgren_ionization_front}, we see that the thickness of our ionization front is on the order of $\tau\sim10$, while the overall volume occupies $\tau\sim200$ (1000 cells at $\tau_\text{cell}\sim0.2$). The ratio of these two sizes is $\sim20$, which is comparable to the speedup we obtain in Figure \ref{fig:StromSlabErrorCombined}, albeit a factor of 2 larger. We will see in Section~\ref{sec:timestep_limiter_tests} that the non-local timestep limiter has introduced a factor of 2 slowdown to this test, which may be responsible for this discrepancy.
% I think the above paragraph is self-evident

\subsection{Non-local timestep limiter tests}
\label{sec:timestep_limiter_tests}

\begin{figure}[h!tb]
    \centering
    \includegraphics[width=1.0\linewidth]{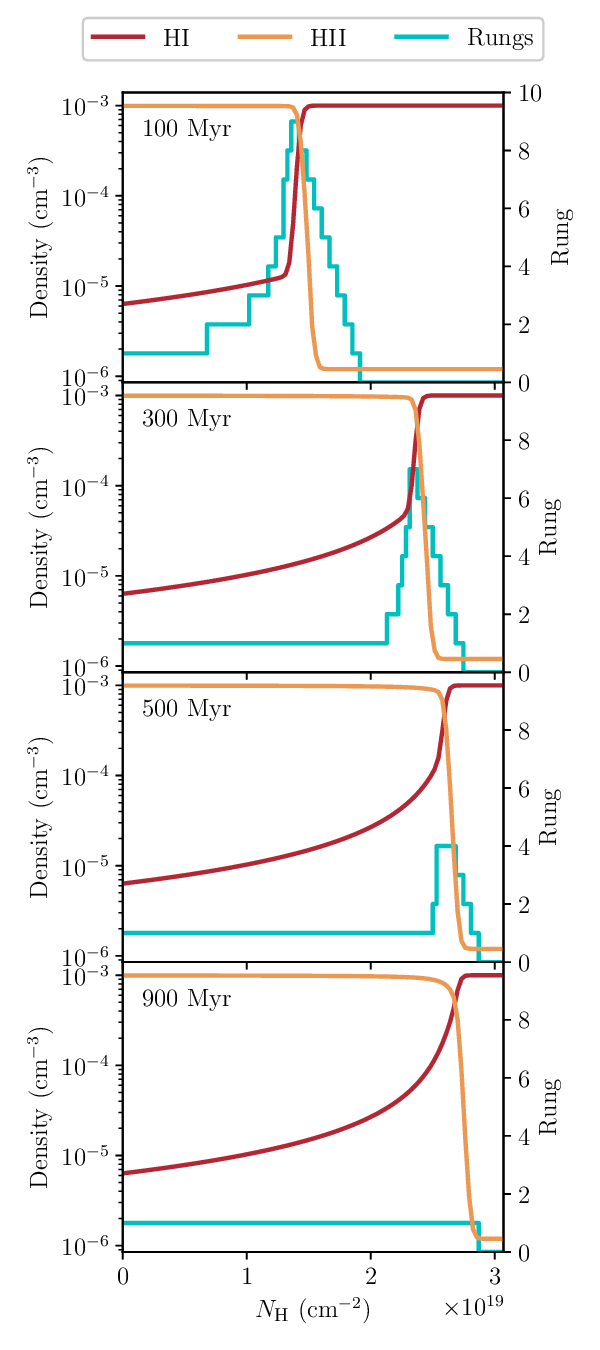}
    \caption{Distribution of timestep rungs as a function of depth into the slab for an evolving ionization front. Time evolution is shown moving from the top plot down to the bottom plot. The cyan line shows which timestep rung each fluid element sits on (right axis). The timestep is shortest right at the ionization front where the rate of change of $\text{HI}$ is largest. Timestep choices are projected downstream into the slab out to a depth of $\tau_\text{lim}= 4$ so that deeper cells anticipate the incoming ionization front. Recall that each rung denotes a factor of 2 smaller timestep, so the linear decrease in rung past the ionization front amounts to an exponential increase in timesteps.}
    \label{fig:rungs_example}
\end{figure}

\begin{figure}[h!tb]
    \centering
    \includegraphics[width=1.0\linewidth]{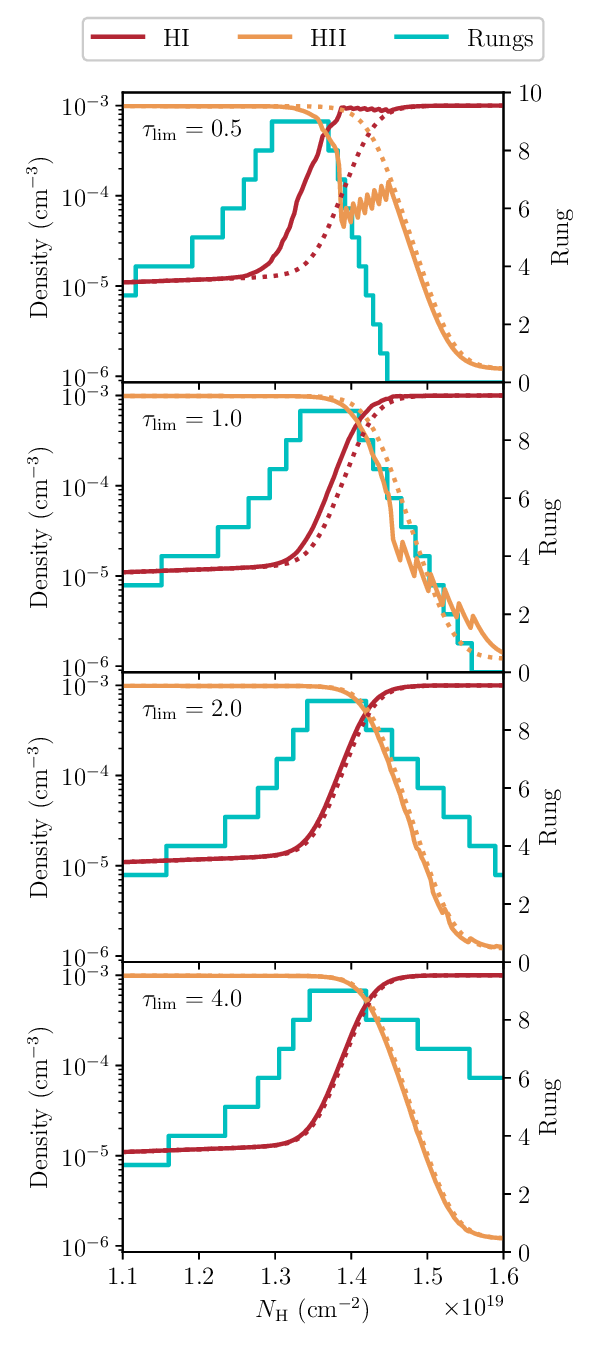}
    \caption{Plot of solution and distribution of timestep rungs for different choices of the non-local timestep limiter's $\tau_\text{lim}$. All panels show the solution at 100 Myr from Figure \ref{fig:rungs_example} zoomed in on the ionization front, with a resolution of $\tau_\text{cell}\sim 0.2$, and varying $\tau_\text{lim}$ choices. The dotted line shows the fiducial solution. An insufficient $\tau_\text{lim}$ produces a simulation with excess neutral gas, since the evolution of the ionization front stalls when deeper elements do not update their flux in time.
    }
    \label{fig:compare_timestep_limiter}
\end{figure}

%Should we set the criterion first before we test it (3.2)? Alternately, you could just declare a $\tau_{lim}$ choice previously and then justify it here. 

%In Section \ref{sec:nonlocal}, we developed a non-local timestep limiter that would project timestep choices from fluid elements with short timesteps onto neighbouring elements deeper into the cloud, out to some depth $\tau_\text{lim}$. This criterion is similar to the one proposed by \citet{saitoh_necessary_2009} to capture shocks in SPH simulations. 

Here, we demonstrate the behaviour of the non-local timestep limiter in simulations of evolving ionization fronts, and examine the choice of $\tau_\text{lim}$. 
Recall that timesteps are organized onto discrete rungs (Equation \ref{eqn:rung_equation}), where each subsequent rung shortens the timestep by a factor of two. For a global timestep $\Delta t_\text{global}$, elements on rung $r$ take a timestep ${\Delta t_\text{global}}/{2^r}$. Figure~\ref{fig:rungs_example} shows an example of an ionization front evolving towards equilibrium with the timestep limiter applied; the distribution of timestep rungs is shown alongside this evolution. 
Here, the timestep is shortest at the ionization front, where the rate of change of chemistry is strongest. A fluid element projects its timestep choice onto downstream neighbours with longer timesteps out to a depth of $\tau_\text{lim}\sim 4$. 
%Neighbours within this projection are then forced to choose the same timestep as the projecting element. 
%Note that these neighbours carry information on where this first element is, so that this timestep choice is not projected indefinitely as more neighbours adjust. 
For each depth $\tau_\text{lim}$ thereafter, the fluid elements are limited to twice the upstream timestep and so on, following an exponential profile as is apparent in the figure.  In practice, the process halts once rung 0 (the base timestep) is reached. 
As is clear in first panels of Figure~\ref{fig:rungs_example}, the rung distribution is fairly symmetric around the front and thus the overhead of the projected timesteps is small.
As the simulation approaches equilibrium, all elements relax to long timesteps, as shown in the lowest panel of Figure~\ref{fig:rungs_example}.  

Figure~\ref{fig:compare_timestep_limiter} illustrates how using an insufficient limiter underestimates the overall photoionization and thus produces a simulation with excess neutral gas. This behaviour arises for $\tau_\text{lim} \lesssim 2$, as deeper elements do not update their flux in time.  A symptom of this is sawtooth oscillations at rung boundaries in the solution downstream from the front (seen in the upper panels of the figure).  This is due to those elements evolving using a stale flux that was not updated often enough to account for the lowering upstream opacity.  The sawtooth error is mostly suppressed at $\tau_\text{lim}=2$, but is still slightly evident.  These downstream errors are very sensitive to the timestep and can be easily suppressed via the non-local limiter applied to those elements. 

\begin{figure}[!tb]
    \centering
    \includegraphics[width=1.0\linewidth]{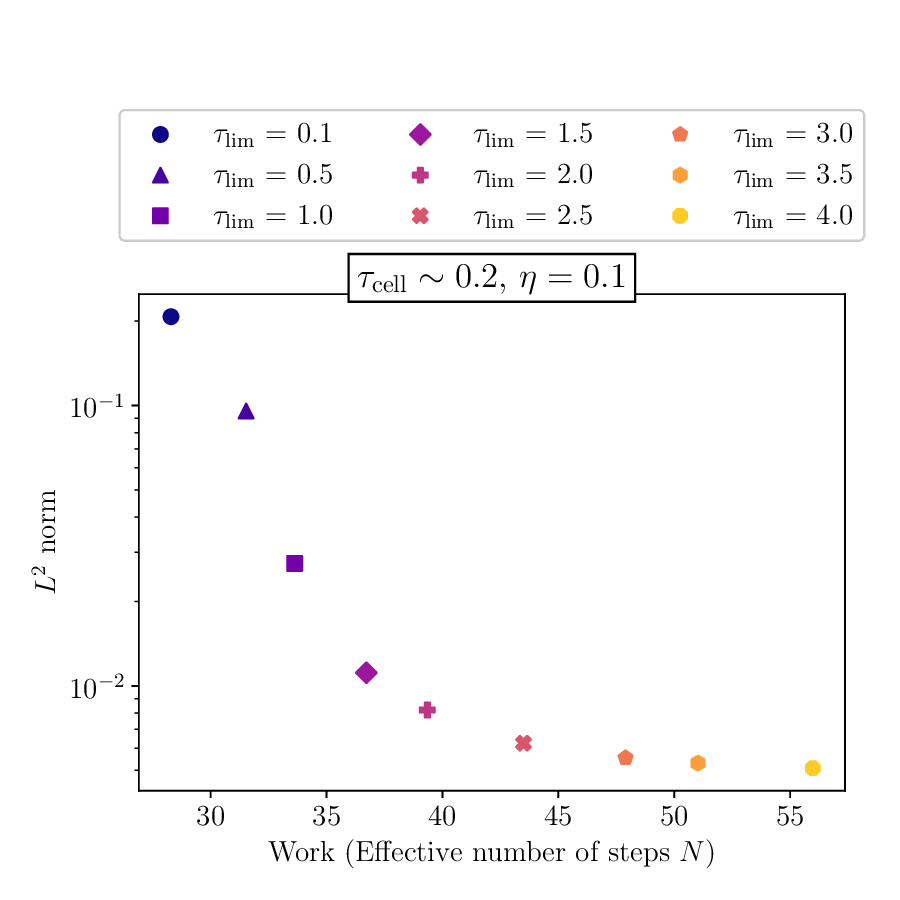}
    \caption{Error associated with each choice of timestep limiter compared to computational expense. Note that unlike Figure \ref{fig:StromSlabErrorCombined}, the x-axis here is linear. We choose to use $\tau_\text{lim}=4$ since it is accurate, qualitatively correct (see Figure \ref{fig:compare_timestep_limiter}), and is only about 50\% more expensive than $\tau_\text{lim}=2$, the first option to achieve less than 1\% error ($\tau_\text{lim}=2$ still shows small qualitative errors, see Figure \ref{fig:compare_timestep_limiter}).}
    \label{fig:quantify_error_on_limiter}
\end{figure}

%These errors could be fixed by lowering the timestep further 
% We saw this in Figure 1, leading error term on a per-step basis is $\Delta t^3$, since when you take $\frac{n}{\Delta t}$ steps through the volume your plot scales as $\Delta t^2$? 
%or by increasing the order of the RT solver. 
%which would require saving the RT from step-to-step, and knowing how long ago you saved it. Downside: possibility of enormous flux jumps. Future work stuff. 
%The more practical fix is to apply 
%downstream from the ionization front.  since these are the only elements which are experiencing an error in $\Delta N_\text{HII}$. 

Figure~\ref{fig:quantify_error_on_limiter} shows that the non-local timestep limiter can reduce this error from $>20\%$ (at $\tau_\text{lim}=0.1$) to $<1\%$ ($\tau_\text{lim}=2.0$), but incurs an increase in computational expense, some of which is linked to the front stalling without the limiter.  Increasing from $\tau_\text{lim}=2.0$ to $\tau_\text{lim}=4.0$ has diminishing returns in accuracy, with a 50\% increase in expense.  However, Figure \ref{fig:compare_timestep_limiter} shows that $\tau_\text{lim}=2.0$ still exhibits small errors in the $\text{HII}$ fraction at $N_\text{H}\sim1.5\times10^{19}\text{ cm}^{-2}$. We prefer a smooth, monotonically decreasing $\text{HII}$ fraction, and therefore we choose to use $\tau_\text{lim}=4.0$.
%Now, do we understand why $\tau_\text{lim}\sim 4$ is the correct depth for our limiter? No, but Figure \ref{fig:quantify_error_on_limiter} shows that it is an acceptable choice, and not overly expensive. 
Note that the earlier tests in Section \ref{sec:adaptive_timestep_test} indicating that the adaptive solution required one tenth the work of the fixed timestep solution used this value of $\tau_\text{lim}=4.0$.
%This choice is more than sufficient to alert neighbouring cells of the incoming front. The cost of increasing our limiter to $\tau_\text{lim}=4.0$ is far less than the speedup gained by using the adaptive timestep method. 

\section{Discussion} \label{sec:discussion}

\subsection{Speedup and reverse ray tracing}

In Section \ref{sec:adaptive_timestep_test}, we found that the adaptive timestep was capable of achieving a set accuracy for a fraction of the work of the fixed timestep solution. For our localized front test this amounted to a 10 times speedup, dependent on the width of the slab. In general, the speedup achieved by this method will be inversely proportional to the fraction of the volume that requires short timesteps. 

In a typical galaxy disk, HII regions make up around 0.1\% of the volume of the mid-plane interstellar medium (about 1\% by mass). 
% Can cite Tielens 2005 but not critical
% ({$10^{-9}-10^{-12}$}) this is much smaller than std references (e.g. Tielens) (I checked the Tielens ISM table and they listed "-" for the volume fraction :P )
% HII regions ~ 1-10 pc in size. Volume 1-1000 pc^3
% ISM 25 kpc in radius, 100-1000 pc in height (order of mag.), 
% so volume of ISM ~5e11 pc^3 sure
%and evolve on a timescale much shorter than the galactic dynamic time [\textbf{what comparison?}]. 
% t_rec = 1/(alpha*nH) = 1/(2.59e-13 cm^3/s * 1e3 cm^3) ~ 3.86e9 s ~ 100 yr
% t_gal ~ 1 Myr?
% Characteristic time does not matter as much as volume ratio so long as t_rec << t_gal
As a result, the RT calculation costs for HII regions are minimal.  The speedup relative to a global RT calculation saturates at $\sim 100$ times speedup, due to fixed costs, such as building the tree for \textsc{trevr2} \citep{grond_trevr_2019}. 
%Amdhal's Law. Here, the irreducible cost is that we always have to build the tree --- there is a ceiling to our speedup (100x). More likely, this development means we can actually simulate evolving HII regions instead of glossing over them.
Reverse RT is necessary to achieve this speedup, as it is capable of computing the radiation field locally in regions where the flux is changing rapidly.

An intrinsic limitation of reverse RT is that it cannot count photons.  For example,  our predictor-corrector scheme tends to underestimate of the total photoionization while a front is expanding and to overestimate it when source brightness declines. % Section 3.2 and 3.3? Figure 5 and also 9
We cannot use photon counting to correct such errors but we can constrain them to be as small as desired via the timestep criterion.  If the predictor step also used a predicted flux it would help overcome these preferences.  This would require estimating the future change in flux based on past steps.
% Underestimate is linked to reverse ray-tracing, because we don't count photons. Could cure this error by storing F-dot for change in flux, making that update second-order too?
% How would this change react to updating exp(-tau) using predicted chemistry values? Is there any chance that this type of prediction exhibits a more non-linear behaviour that requires a more complex change to predictor-corrector that we haven't considered?

%% Expense vs. iterative solver %%
\subsection{Expense vs. iterative solvers}

The idea to use an adaptive timestep solver rather than an iterative solver (as in \citealt{mellema_c2-ray_2006}) was inspired by work on physics engines by \citet{muller_detailed_2020}, who demonstrated improved accuracy and energy conservation for a fixed amount of work when a reduced timestep was employed rather than an iterative constraint solver. % This method could solve constraints at the same expense as iterative solutions, but the shorter timesteps enabled... better energy conservation

The iterative approach of \cite{mellema_c2-ray_2006} requires repeated global radiative transfer solves at every step.   On the other hand, using photon counting as constraint on the iterations enables accurate evolution of the total ionized mass without requiring small timesteps.   
Their Str\"omgren test (covering 4 recombination times) can be compared the one in our Section~\ref{sec:adaptive_timestep_test} (covering 1 recombination time).  Their Figure~3 shows their iterative method gets accurate results with 25 steps per recombination time, comparable to 25,000 steps without iterations.  Their base method converges slowly without the iterations.  Our Figure~\ref{fig:StromSlabErrorCombined} shows our second-order method achieves similar accuracy with 300 {\it fixed} timesteps per recombination time.  Our adaptive timestep scheme achieves this result with $\sim 40$ effective steps (accounting for reduced work by elements on longer steps).  On the other hand, \cite{mellema_c2-ray_2006} requires $\sim 10$ iterations, a multiplier to the work.  So for this test problem the work of our method is similar to iterative approach.   The work for the iterative approach is connected to the ionization and/or recombination time and does not change depending on how ionizing regions are distributed. 
In general, such as in 3D simulations, where ionization fronts are a much smaller fraction of the volume, our method would continue to dramatically lower the required work. 

%We claim that our method has comparable/cheaper computational expense to an iterative solver for RT and chemistry. This claim is supported by the tests in Section \ref{sec:adaptive_timestep_test}, which compare our solver to an equivalent fixed-timestep solution. 
%In the case where an iterative solver does not have an adaptive timestep, the volume is forced to take small timesteps everywhere to capture the evolution of ionization fronts correctly, as this ensures that each element can respond to a changing RT state. Meanwhile, our method adapts the timestep, only taking short timesteps exactly where it is necessary --- in this case, our method would be less expensive than the iterative solution.

%In the case where an iterative solver \textit{also} adapts the timestep throughout the volume, our solver is equally expensive. Here, the iterative method is not saving any computation time; the timestep has been lowered near the ionization front, and then some number of iterations are necessary to converge on the correct solution. The expense here is comparable to our solver, as we also take some necessary number of short timesteps near the ionization front to obtain the correct solution. Iterative solvers are effectively doing the same work as our adaptive timestep method, without the benefit of self-consistent ionization or opacity averaged over the time interval.

%% Caveat about scaling %%
\subsection{Realizing the order of convergence in practice}

%Trying not to undermine this entire section by bringing this up!  
We have already seen in Section \ref{sec:adaptive_timestep_test} that when an adaptive timestep is used, our solver does not give exact second-order scaling. Our method achieved a scaling of around $-1.7$ between $\eta=0.5$ and $\eta=0.1$ (Figure~\ref{fig:StromSlabErrorCombined}). 
However, this issue affects any adaptive timestep solver, as neighbouring elements on longer timesteps contribute lower order (predicted) estimates that affect local updates.
%The idea is to control the absolute error by ensuring that only elements undergoing small changes in $\Delta N_\text{HII}$ are allowed to take large steps. 
%The adaptive timestep and the non-local timestep limiter will remain effective at reducing the cost of simulating evolving radiation fronts, and the second-order convergence of our integrator was ultimately necessary for the scaling of the adaptive timesteps with $\eta$ to exceed first order convergence, as was shown in Section~\ref{sec:adaptive_timestep_test}.
\citet{pakmor_improving_2016} observed similar behaviour for the second-order integrator in the \textsc{arepo} code. While it achieved second-order results for relatively homogeneous tests, it did not do so for zoomed-in cosmological simulations with a wide-range of timesteps.

\subsection{Non-local timestep limiters}

% This is re-treading ground. I'm probably the only person who's worried about justifying overlap between our limiter and the Saitoh & Makino limiter. They are separate things, they are going to need separate limiters, I don't need to spell it out.

%We found that the non-local timestep limiter was always necessary to resolve the evolution of the ionization front, even in test cases where the optical depth per fluid element was large ($\Delta\tau_i\gg 1$). In cases where $\Delta\tau_i>\tau_\text{lim}$, it was still necessary for each cell to be within 1 timestep rung of their neighbour. At the typical resolution of contemporary galaxy-scale simulations (with mass resolutions $M_\text{gas}\sim10^3M_\odot$ and resolving densities up to $n_\text{H}\sim 10^4\text{ cm}^{-3}$), neutral elements in the interstellar medium will achieve $\Delta\tau_i>\tau_\text{lim}$. 
%In this case, our non-local timestep limiter takes a form which is very similar to the restriction proposed by \citet{saitoh_necessary_2009} for hydrodynamic timesteps in SPH, whereby each particle chooses a timestep that is within a factor of 4 of their neighbours. 

Tests in this paper used a 1D slab geometry, so it was always trivial to project timesteps downstream. In a 3D simulation, this is no longer trivial, and a naive interpretation would be to project timestep choices in all directions out to some depth. This would excessively limit cells that are already ionized to short timesteps. 
We can re-establish the directionality from our 1D tests by only projecting our timestep choice onto neighbouring fluid elements that are experiencing a lower flux. This does not, however, account for radiation from multiple sources arriving from multiple directions. So, some additional testing will be necessary to confirm that we can still easily project timesteps in the downstream direction only.

\section{Conclusions} \label{sec:conclusions}

In this paper, we presented an adaptive timestep radiative transfer scheme for use in simulations of galaxies. We showed that this scheme produces second-order scaling in idealized one-dimensional tests. We developed an adaptive timestep framework to reduce our timestep in regions where the radiation state is changing rapidly, and demonstrated that this framework significantly reduces computational expense when compared to an equivalent fixed-timestep integration method. We also implemented a non-local timestep limiter for fluid elements that are downstream from to the ionization front, which ensures that elements on long timesteps are awoken before the radiation front arrives. We found that the cost of this non-local timestep limiter is small relative to the speedup achieved by the adaptive timestep method, and that using an insufficient limiter tends to systematically underestimate the photoionization of the gas.

A key strength of this method is solving the evolution of radiation and chemistry through non-equilibrium states, while remaining competitive with the cost of iterative RT solvers. The adaptive timestep is independent of resolution and scales with the ionization state, preventing gas which is not affecting the radiation state from demanding short timesteps. 
% Directly my next step, not just arbitrary future work
Our next step will be to implement this integration scheme in a full 3D radiative transfer routine (\textsc{trevr2}, \citealt{wadsley_trevr2_2024}), and apply it to evolving radiation fields within a full galaxy simulation using the \textsc{Gasoline2} code \citep{wadsley_gasoline2_2017}. This will require updates to the non-local timestep limiter to search for neighbouring fluid elements in a full 3D volume.%, as the direction of travel of the radiation front is not trivial to define as in the 1D tests presented in this paper.

In a future paper, we will present a sub-grid model for radiation and ionization states that incorporates multiple gas phases within a single fluid element (e.g. ionized, atomic, and molecular hydrogen). At the resolution achievable by galaxy simulations, the transition from ionized to atomic gas, and atomic to molecular gas, can occur on the scale of a single fluid element, 
so a sub-grid model is necessary to correctly model the propagation of ionization and dissociation fronts, as well as conserve energy and number of photons. This is all moving towards our final goal of a full galaxy simulation with self-consistent formation of molecular hydrogen, which will require combining the adaptive timestep method derived in this paper with a sub-grid model for ionization fronts and photodissociation regions. % capable of handling the... fact that the formation of molecular gas is controlled by radiative transfer balances that occur in dense gas on small scales, unresolved in galaxy simulations.
%Moving forward, we intend to apply this method to simulations of realistic galaxies with the BESPOKE project [{cite}], and simulations of dwarf galaxies [{7 dwarfs? cite}].

% AAS only
%\begin{acknowledgments}
%This research was funded by NSERC...
%\end{acknowledgments}

\section*{Acknowledgments}
P.O. acknowledges funding support from the NSERC CGS-D program. J.W. is supported by an NSERC Canada Discovery Grant.

% AAS style only
%\begin{contribution}
%Padraic Odesse was responsible for writing and submitting the manuscript. James Wadsley proposed the initial concept and edited the manuscript. 
%\end{contribution}

%\facilities{HST(STIS), Swift(XRT and UVOT), AAVSO, CTIO:1.3m, CTIO:1.5m, CXO}

% AAS style only
%\software{Gasoline \citep{wadsley_gasoline2_2017},  
%          Cloudy \citep{ferland_cloudy_2013}, 
%          }

\bibliography{myBibliography}{}
\bibliographystyle{aasjournalv7}

\end{document}